\documentclass[letterpaper,twocolumn,10pt]{article}
\usepackage{usenix-2020-09}

\usepackage{amsmath,amssymb,amsfonts,stmaryrd}
\usepackage{booktabs}
\usepackage{multirow}
\usepackage{array}
\usepackage{enumitem}
\usepackage{tikz}
\usetikzlibrary{arrows.meta,positioning,shapes.geometric,fit,backgrounds,calc}
\usepackage{pgfplots}
\pgfplotsset{compat=1.18}

\newcommand{\sys}{\textsc{OrderSeal}}
\newcommand{\ncclA}{Version~1}
\newcommand{\ncclB}{Version~2}
\newcommand{\eqbits}{=_{\text{bits}}}
\newcommand{\neqbits}{\neq_{\text{bits}}}

\setlist[itemize]{leftmargin=*,nosep,topsep=2pt}
\setlist[enumerate]{leftmargin=*,nosep,topsep=2pt}

\begin{document}

\date{}

\title{\Large \bf
\sys{}: Verifying Cross-Version Reduction-Order Equivalence\\
in Collective Communication Libraries
}

\author{
  {\rm Chengyu Zhang}\\
  Shanghai Jiao Tong University\\
  \texttt{charlie.zhang@sjtu.edu.cn}
  \and
  {\rm Wenxin Zheng}\\
  Shanghai Jiao Tong University\\
  \texttt{wxzheng98@gmail.com}
}

\maketitle

\begin{abstract}
LLM training routinely upgrades collective libraries like NCCL for new features, yet silent changes in reduction semantics break bitwise alignment during resumed training or post-training. Existing methods either re-run expensive training unsoundly, demand invasive kernel rewrites for reproducible summation, or model chunk transfers without exact reduction trees and compiler semantics.

We observe that cross-build divergence is topology-sensitive yet finalized inside the native host planner before launch, while production schedules repeat periodically across large tensors. Based on this observation, we design \sys{}, a verification system that checks cross-version reduction-order equivalence in unmodified NCCL builds without re-training. \sys{} seals build-time compiler semantics, replays metadata-only traces through the native host planner before launch via shadow-state bisimulation, and proves equivalence offline on a periodic Reduction IR. On 16 Hopper GPUs across two NCCL releases, \sys{} isolates spread-placement divergence with bit-exact GPU witnesses, adds 0.73\% capture overhead, and replays 2.36$\times$ faster with 79.1\% less memory.
\end{abstract}

\section{Introduction}
\label{sec:intro}

Large-scale distributed deep learning and scientific computing depend on collective communication libraries such as NVIDIA NCCL, MPICH~\cite{thakur2005optimization}, and Open MPI~\cite{gabriel2004openmpi} to synchronize gradients across thousands of accelerators~\cite{narayanan2021megatron,jiang2024megascale}. Multi-week training runs consume millions of GPU-hours, making \emph{bitwise alignment} across executions an operational necessity for resuming checkpoints after faults, diagnosing silent data corruptions and GPU memory bit flips~\cite{zheng2025save,zheng2026sdcs}, bisecting loss spikes~\cite{wortsman2024smallscale}, reproducing benchmarks~\cite{pineau2021improving,bouthillier2021accounting}, and auditing deterministic pipelines~\cite{he2025defeating,atil2025nondeterminism}.

Even under deterministic GPU compute kernels and fixed random seeds~\cite{pham2020problems,zhuang2022randomness}, upgrading or rebuilding the collective communication library itself silently breaks reproducibility. Replacing NCCL \ncclA{} with \ncclB{} under fixed model code, checkpoint weights, inputs, cluster hardware, and GPU placement can alter floating-point reduction orders. IEEE-754 addition is non-associative~\cite{goldberg1991every,ieee754_2019}, so any shift in parenthesization, ring or tree rank order, protocol operand direction, or compiler arithmetic flags flips low-order bits and breaks bitwise alignment from step~0.

Current techniques cannot qualify unmodified production collective libraries for bit-exact equivalence. End-to-end re-execution and differential testing~\cite{pham2019cradle,laguna2020varity} remain unsound across unseen inputs, suffer from compute-side noise, and waste massive GPU time and memory at LLM scale. Reproducible summation libraries such as ReproBLAS~\cite{demmel2013fast,demmel2015parallel} and ExBLAS~\cite{collange2015numerical,iakymchuk2015exblas} require invasive kernel rewrites with heavy runtime overhead. Collective synthesizers and transport IRs such as SCCL~\cite{cai2021sccl}, TACCL~\cite{shah2023taccl}, and MSCCLang~\cite{cowan2023mscclang} track chunk movement without exact reduction parenthesization, operand direction, or compiler flags, while offline planner emulators drift from native runtime heuristics.

We observe that cross-build reduction divergence is highly sensitive to cluster topology yet completely finalized inside the native host planner prior to kernel launch, while production schedules tile large tensors in repeating spatial periods without requiring physical transport identity for bit-equivalence. Based on these observations, executing each candidate build's real native host planner up to a surgical pre-launch cutoff and advancing communicator state via shadow-state bisimulation captures exact version-specific schedules without model computation or emulation drift. Sealing build-time compiler and dispatch semantics once per build further enables lowering native plans into a compressed periodic representation verifiable offline in $O(1)$ time with respect to tensor length.

To this end, we design \sys{}, a four-stage verification system that checks cross-version reduction-order equivalence in unmodified production collective libraries without model re-training. \sys{} decouples build qualification, online trace capture, cluster-side plan replay, and pure-offline formal verification into contract-isolated stages connected by content-hashed artifacts.

\textbf{\sys{} seals build-time compiler and dispatch semantics into a self-verifying model while isolating probes without mutating internal library layouts.} Stage~1 audits actual compiler invocations under a trusted-compiler source-semantics model to enforce strict IEEE-754 flags, zero virtual-ISA JIT fallback, and dispatch closure, compiling isolated \emph{Subject}, \emph{Capture}, and \emph{Plan-Probe} roles verified for exact struct-layout parity.

\textbf{\sys{} captures metadata-only workload traces and replays them through each candidate build's native host planner without launching device kernels.} Stage~2 records asynchronous API metadata in one baseline run with zero device allocations and quotients out virtual addresses while preserving partial-order causality, allowing Stage~3 to cut execution right after native plan finalization using shadow-state bisimulation and three-layer no-launch traps.

\textbf{\sys{} lowers native schedules into a compressed periodic Reduction IR and proves equivalence via two-tier verification with pure-integer witness validation.} Stage~4 encodes Ring and Tree plans with exact protocol operand direction offline on CPU, aligns distinct partitions via least-common-multiple (LCM) refinement, discharges isomorphic DAGs via linear-time structural induction, and solves distinct roots via floating-point SMT certified in pure-integer reference arithmetic.

We implement \sys{} targeting NVIDIA NCCL and evaluate it over a 2-node, 16-GPU Hopper cluster across different NCCL versions. Automated topology search across four non-isomorphic GPU placements and message sizes from 64~KiB to 128~MiB proves equivalence on full, compact, and paired placements while isolating divergence exclusively to spread placement (GPUs 0, 2, 4, and 6), with predicted witness bits matching real GPU outputs bit-for-bit (1 to 2,016 ULPs). On deterministic Megatron-LM GPT and Qwen3.5-2B runs (DP=8), \sys{} formally localizes step-0 cross-version divergence across all eight ranks while adding 0.73\% capture overhead, replaying 2.36$\times$ faster end-to-end, and cutting peak GPU memory by 79.1\% compared to re-training.

To sum up, we make the following contributions:
\begin{itemize}
  \item We formulate cross-build collective consistency as scoped formal reduction-order equivalence and characterize how topology, protocol direction, and compiler flags break bitwise alignment.
  \item We introduce build-time semantic sealing under a trusted-compiler model, pairing self-reconstructing static models with zero-layout-mutation \emph{Subject}, \emph{Capture}, and \emph{Plan-Probe} library roles.
  \item We design metadata-only trace quotienting, native no-launch plan replay with shadow-state bisimulation, and a periodic Reduction IR with SMT and pure-integer witness validation.
  \item We implement \sys{} and evaluate it on 16 Hopper GPUs, achieving bit-exact hardware divergence localization at 0.73\% capture overhead and 2.36$\times$ faster replay.
\end{itemize}

\section{Background and Motivation}
\label{sec:motivation}

Upgrading a collective communication library while holding workload code, initial weights, hardware topology, rank placement, and deterministic compute fixed can still break bitwise alignment. Examining the underlying numerical and runtime mechanisms clarifies why existing verification techniques fall short.

\subsection{Anatomy of Cross-Build Numerical Drift}

Distributed training frameworks invoke collective reductions such as \texttt{AllReduce} and \texttt{ReduceScatter} to aggregate gradients across data-parallel and tensor-parallel ranks~\cite{shoeybi2019megatron,li2020pytorch}. Bit-level output drift across builds of the same collective library stems from three coupled sources.

\paragraph{IEEE-754 Non-Associativity and Operand Direction.}
Finite-precision floating-point addition violates real associativity, meaning $(a \oplus b) \oplus c \neq a \oplus (b \oplus c)$ in general~\cite{goldberg1991every,higham1993accuracy}. Altering reduction parenthesization, permuting child accumulation order in a spanning tree, or swapping binary operand positions changes intermediate rounding, overflow boundaries, and signed-zero outcomes (\texttt{+0.0} versus \texttt{-0.0}). Inside GPU collective kernels, operand order shifts even with wire protocol selection: low-latency protocols (\texttt{LL}, \texttt{LL128}) place incoming peer data on the left and local data on the right, whereas bulk throughput protocols (\texttt{Simple}) place local data on the left and incoming data on the right. Switching protocols alone flips binary operand order at every reduction node.

\paragraph{Adaptive Stateful Host Planning.}
Production collective libraries do not execute a fixed reduction tree per API call. A stateful host planner probes intra-node NVLink and PCIe switches, inter-node InfiniBand NICs, buffer alignments, communicator capabilities, and protocol thresholds to choose an algorithm (Ring versus Tree), wire protocol, channel count, chunk size, and loop-tail decomposition~\cite{thakur2005optimization,li2020evaluating}. Minor cost-model updates or topology-graph heuristics between consecutive releases such as NCCL \ncclA{} and \ncclB{} can reshape the reduction DAG for specific GPU placements or message sizes.

\paragraph{Compilation and Code-Generation Semantics.}
Identical source code and host schedules can still diverge across builds when multi-stage GPU toolchains (driver, host compiler, device assembler, and device linker) differ in associative fast-math flags, fused multiply-add (FMA) contraction, subnormal flush-to-zero (\texttt{FTZ}), preprocessor macros, or driver-dependent runtime JIT compilation of virtual-ISA (PTX) code~\cite{monniaux2008pitfalls,boldo2015verified,guo2020pliner}.

\begin{table}[t]
\centering
\caption{Comparison of approaches for cross-build bit-exact collective verification.}
\label{tab:approach_comparison}
\footnotesize
\setlength{\tabcolsep}{3.5pt}
\begin{tabular}{@{}p{2.15cm}p{2.05cm}p{3.55cm}@{}}
\toprule
\textbf{Approach} & \textbf{Mechanism} & \textbf{Limitation for Bit-Exact Verification} \\
\midrule
End-to-end re-execution & Run full training on builds $A, B$ & Unsound on one trajectory, confounded by compute noise, high GPU time/memory \\
Offline planner emulation & Re-implement cost model statically & Semantic drift from live hardware probing, state, and release heuristics \\
Transport / schedule IRs & Model chunk flows (\texttt{send}/\texttt{recv}) & Under-specified numerics: omits parenthesization, operand direction, and FP flags \\
\textbf{\sys{}} & \textbf{Native no-launch replay + Periodic IR} & \textbf{Scoped formal proof or bit-exact GPU witness at low time and memory cost} \\
\bottomrule
\end{tabular}
\vspace{-4pt}
\end{table}

\subsection{Empirical Motivation and Problem Formulation}

To test cross-version drift on real hardware, we ran deterministic Megatron-LM training (DP=8, fixed seed, deterministic cuBLAS workspace) on two 8-GPU NVIDIA Hopper nodes under spread placement (\texttt{0,2,4,6} per node) comparing NCCL \ncclA{} (Build~$A$) and \ncclB{} (Build~$B$). Same-version reruns (\ncclA{} repeat~0 vs. repeat~1 and \ncclB{} repeat~0 vs. repeat~1) produced bit-identical parameters and gradients across all 8 steps on both a 4-layer GPT model and a 24-layer Qwen3.5-2B model. Comparing \ncclA{} against \ncclB{} diverged immediately at \emph{step~0} on every trial pair despite identical hardware, seeds, and compute. Sweeping four non-isomorphic GPU placements across the same cluster showed zero divergence on full-node (\texttt{0..7}), compact (\texttt{0..3}), and paired (\texttt{0,1,4,5}) placements across all message sizes, isolating the regression strictly to spread placement.

Table~\ref{tab:approach_comparison} contrasts why existing techniques cannot reliably qualify such upgrades. Full re-execution is costly and unsound across unseen inputs. Offline planner emulators drift from native binaries. Schedule synthesis IRs~\cite{cai2021sccl,shah2023taccl,cowan2023mscclang} abstract away floating-point reduction trees. \sys{} instead formulates cross-build verification as a \emph{scoped, conditional formal equivalence problem} over an observed baseline trace $\mathcal{T}$. For each selected reduction call $c \in \mathcal{C}_{\text{sel}}$ over $R_c$ ranks, output rank set $\mathcal{O}_c$, logical elements $[0, N_c)$, and declared per-invocation operand domain $\mathcal{D}$ (finite floating-point operands at every reduction step), \sys{} checks:
\begin{equation}
\label{eq:equiv}
\begin{aligned}
&\forall r \in \mathcal{O}_c,\ \forall e \in [0, N_c),\ \forall \mathbf{x} \in \mathcal{D}^{R_c}: \\
&\qquad \llbracket E_A(c, r, e) \rrbracket(\mathbf{x}) \eqbits \llbracket E_B(c, r, e) \rrbracket(\mathbf{x})
\end{aligned}
\end{equation}
where $E_V(c, r, e)$ denotes the ordered binary reduction DAG lowered from build $V$'s native execution plan and build-bound semantic model. Under fixed external context and race-free stream synchronization, proving Equation~\ref{eq:equiv} on every collective in step $t$ inductively guarantees identical collective inputs at step $t+1$.

\section{\sys{} Design}
\label{sec:design}

\begin{figure*}[t]
\centering
\resizebox{\textwidth}{!}{%
\begin{tikzpicture}[
  node distance=0.42cm and 0.48cm,
  box/.style={rectangle, draw=black!75, rounded corners=2pt, fill=white, align=center, font=\footnotesize, inner sep=4pt, minimum height=0.72cm},
  art/.style={rectangle, draw=blue!60!black, dashed, rounded corners=2pt, fill=blue!4, align=center, font=\scriptsize, inner sep=3.5pt},
  dom/.style={rectangle, draw=black!45, rounded corners=4pt, fill=gray!6, inner sep=5.5pt},
  arr/.style={->, >=Stealth, thick, draw=black!80}
]
  \node[box, text width=2.55cm] (s1) {\textbf{Stage 1}\\Build Qualification\\\& Model Sealing};
  \node[art, below=0.35cm of s1, text width=2.55cm] (mb) {Sealed Model $\mathcal{M}_B$\\+ Isolated Roles\\($B_{\text{subj}}, B_{\text{cap}}, B_{\text{probe}}$)};

  \node[box, right=0.8cm of s1, text width=2.15cm] (wl) {Unmodified\\Workload\\(Single Run)};
  \node[box, right=0.45cm of wl, text width=2.4cm] (s2) {\textbf{Stage 2}\\Call Capture \&\\Trace Quotienting};
  \node[art, below=0.35cm of s2, text width=2.4cm] (tr) {Canonical Baseline\\Call Trace $\mathcal{T}$};
  \node[box, right=0.5cm of s2, text width=2.65cm] (s3) {\textbf{Stage 3}\\No-Launch Replay\\(Build $A$, Build $B$)};
  \node[art, below=0.35cm of s3, text width=2.65cm] (pa) {Canonical Plans\\$P_A$, $P_B$};

  \node[box, right=0.8cm of s3, text width=2.65cm] (s4) {\textbf{Stage 4}\\Periodic IR, LCM\\Refinement \& Prover};
  \node[art, below=0.35cm of s4, text width=2.65cm] (rep) {Formal Verdict,\\Divergence Path \&\\Verified Witness};

  \begin{scope}[on background layer]
    \node[dom, fit=(s1)(mb), label={[font=\scriptsize\bfseries]above:Domain 1: Build Qualification (Once/Build)}] (d1) {};
    \node[dom, fit=(wl)(s2)(tr)(s3)(pa), label={[font=\scriptsize\bfseries]above:Domain 2: Target Cluster (Online Capture \& No-Launch Replay)}] (d2) {};
    \node[dom, fit=(s4)(rep), label={[font=\scriptsize\bfseries]above:Domain 3: Offline (CPU Only)}] (d3) {};
  \end{scope}

  \draw[arr] (s1) to (mb);
  \draw[arr] (wl) to (s2);
  \draw[arr] (s2) to (tr);
  \draw[arr] (tr.east) to[out=0,in=180] (s3.west);
  \draw[arr] (s3) to (pa);
  \draw[arr] (pa.east) to[out=0,in=180] (s4.west);
  \draw[arr] (s4) to (rep);
  \draw[arr, rounded corners=4pt] (mb.south) -- ([yshift=-0.42cm]mb.south) -| ([xshift=0.28cm]d3.east) |- (s4.east);
\end{tikzpicture}%
}
\caption{Four-stage architecture of \sys{} across three execution domains. Build qualification runs once per NCCL revision, online capture records metadata-only traces in a single workload run, no-launch replay invokes each build's real host planner on the cluster, and offline verification proves equivalence or certifies bit-exact witnesses on CPU.}
\label{fig:arch}
\vspace{-4pt}
\end{figure*}
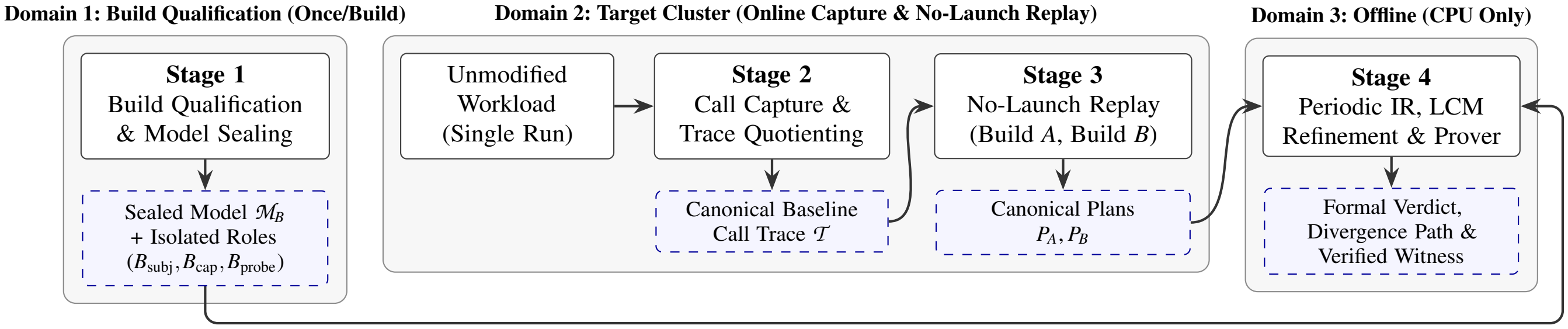

\sys{} verifies cross-build reduction-order equivalence through four contract-isolated stages distributed across three execution domains, as shown in Figure~\ref{fig:arch}. Domain~1 (\emph{Build Qualification}, Stage~1) runs once per library build to bind audited source rules, multi-scope compiler arithmetic, native target binaries, and dispatch tables into a sealed semantic model $\mathcal{M}_B$, alongside isolated runtime roles. Domain~2 (\emph{Target Cluster}, Stages~2 and~3) captures a metadata-only baseline trace $\mathcal{T}$ from a single unmodified workload run and replays it through each candidate build's real native host planner up to a pre-launch cutoff, producing pointer-free plan artifacts $P_A$ and $P_B$. Domain~3 (\emph{Pure-Offline Verifier}, Stage~4) runs entirely on CPU to lower plans into a compressed periodic Reduction IR, compute least-common-multiple (LCM) common refinements, and discharge equivalence via structural DAG induction and \texttt{QF\_FP} SMT solving with independent pure-integer witness validation.

\subsection{Trust Model and Artifact Isolation}
\label{sec:trust}

Decompiling heavily optimized GPU machine code back into mathematical reduction trees is intractable across accelerator microarchitectures, while trusting high-level source code alone ignores numerical drift introduced by compiler flags, macro overrides, or runtime PTX JIT compilation. \sys{} bridges this gap with the \texttt{source\_semantics\_\allowbreak with\_\allowbreak trusted\_\allowbreak compiler} trust model. Human-audited device reduction rules covering operand accumulation order, child-slot order, pre- and post-transforms, and tail-chunk alignment are cryptographically bound to exact source file digests and syntactic anchors (\emph{source semantic closure}). Actual compiler invocations producing the library binary are audited across all compilation stages to enforce strict IEEE-754 arithmetic, round-to-nearest-even (RNE) rounding, preserved input and output subnormals, zero associative fast-math or FMA contraction, and no unauthorized macro overrides (\emph{compilation policy closure}). Extracted device binaries must embed native accelerator machine code (SASS) for the exact target architecture with zero virtual-ISA (PTX) fallback, eliminating driver-dependent runtime JIT drift (\emph{static target-code closure}). Generated host-to-device dispatch tables are bound one-to-one to compiled kernel symbols so every symbolic dispatch identifier observed during replay maps uniquely to an audited source rule (\emph{dispatch closure}).

\paragraph{Asymmetric Solver Trust.}
Stage~4 trusts the bound SMT solver binary and compiler fidelity under audited flags when discharging \texttt{UNSAT} equivalence proofs. For \texttt{SAT} counterexamples, \sys{} places zero trust in the SMT solver or host CPU FPU: every candidate counterexample must independently reproduce bit-divergent outputs in pure-integer software reference arithmetic before \texttt{ReductionNotEquivalent} is certified.

\paragraph{Three-Role Isolation and Zero Layout Mutation.}
Instrumenting a collective library directly risks observer effects where modified internal struct definitions or exported symbols shift field alignments, bitfield packing, ABI compatibility, or planner control flow. \sys{} compiles three isolated roles from each exact source revision: \emph{Subject} ($B_{\text{subj}}$), the unmodified canonical binary under verification, \emph{Capture} ($B_{\text{cap}}$), which observes public API entries and validated enqueues during baseline execution, and \emph{Plan-Probe} ($B_{\text{probe}}$), which executes native initialization and host planning up to the pre-launch cutoff during replay. Neither $B_{\text{cap}}$ nor $B_{\text{probe}}$ alters public headers, exported dynamic symbol tables, device kernel code, or internal struct layouts. All instrumentation state resides exclusively in out-of-band side-tables indexed by runtime object identity. Stage~1 layout probes and binary comparisons check exact field-offset, bitfield, padding, symbol, and device-code parity between $B_{\text{probe}}$ and $B_{\text{subj}}$, binding both auxiliary roles cryptographically to $B_{\text{subj}}$.

\paragraph{Artifact Lineage and Asymmetric Failure Policy.}
Every stage consumes and emits canonical, domain-separated content-hashed artifacts binding exact build identities, upstream digests, and declared scope assumptions, preventing accidental cross-session or cross-build splicing. Online call capture operates \emph{fail-open} so recording faults or queue backpressure never crash, stall, or perturb the live workload, latching an incomplete-trace flag on any drop. All offline stages operate strictly \emph{fail-closed}: missing ranks, unmodeled APIs, violated invariants, or exhausted solver budgets always emit typed non-equivalence verdicts (\texttt{Unsupported}, \texttt{Inconclusive}, or \texttt{InvalidComparison}) rather than heuristic approximations.

\subsection{Stage 1: Build Semantic Qualification}
\label{sec:stage1}

Source-level auditing of a reduction kernel holds only when compilation preserves the exact arithmetic written in source. Accelerator toolchains split compilation across driver, host compiler, device assembler, and device linker stages, where permissive flags such as \texttt{FTZ} or fast-math reassociation enabled in any single stage cannot be undone by strict flags elsewhere. Build environments can also inject flags through environment variables, indirect option files, or preprocessor macros that redirect conditional compilation away from reviewed paths, while code generators synthesize index-based dispatch tables coupling host plans to specialized device kernels.

Rather than trusting declarative build scripts, Stage~1 intercepts actual compiler and code-generator invocations at the OS boundary while building $B_{\text{subj}}$. Bijective compile closure ensures every object file linked into $B_{\text{subj}}$ and every generated dispatch table corresponds one-to-one to a recorded command with all indirect option files expanded and unauthorized environment or macro injections absent. Conservative multi-scope arithmetic derivation evaluates effective floating-point semantics independently across driver, host, device-assembly, and device-link scopes, aggregating \texttt{FTZ} disjunctively across scopes and requiring uniform compliance across every translation unit with rounding, subnormal-preservation, and microarchitecture applicability rules. Single-target native code verification inspects extracted device binaries to confirm pure target-architecture SASS with zero PTX fallback, binding generated dispatch tables one-to-one to compiled kernel symbols.

Stage~1 seals both the derived primitive semantic specifications and their underlying raw audit evidence into a static, self-reconstructing model $\mathcal{M}_B$. Whenever Stage~4 loads $\mathcal{M}_B$ offline, it re-derives every primitive semantic claim directly from the embedded audit evidence and checks exact equality with the stored model. This self-reconstruction decouples offline verification completely from source repositories, compilers, and disassemblers without trusting unverified declarations.

\subsection{Stage 2: Call Capture and Trace Quotienting}
\label{sec:stage2}

Stage~2 records collective communication from a single normal run of an unmodified workload by observing at two internal boundaries: \emph{public API entry} (before parameter validation, preventing failed or aborted calls from vanishing silently) and \emph{validated task enqueue}. Calling threads push lightweight event records into a bounded lock-amortized queue drained asynchronously by a background writer thread. Capture performs zero device memory allocations, zero extra stream synchronizations, and zero tensor payload reads, keeping online overhead $O(1)$ per call regardless of tensor length $N$.

\paragraph{API Partitioning and Re-Entrancy Isolation.}
Every public API of the collective library is statically classified into one of three partitions. \texttt{Capture} covers collectives, point-to-point operations, groups, communicator lifecycle routines, and explicit memory or registration APIs. \texttt{Passthrough} covers stateless read-only queries that cannot affect planning. \texttt{Reject-if-Seen} covers unmodeled stateful features such as one-sided RMA, symmetric windows, dynamic communicator resizing, graph simulation, or custom reductions, which execute unharmed online yet poison offline trace publication. When the library internally invokes its own public allocation or buffer-registration routines during communicator initialization, thread-local origin scopes mark those calls as library-internal so they never pollute the user trace. At scope teardown, a quiescent completion gate drains active producer threads and verifies that every opened call, group, communicator, memory request, and asynchronous initialization job has reached a terminal state before committing each rank's shard.

\paragraph{Trace Quotienting.}
Raw per-process shards contain run-local ephemera including virtual memory addresses, opaque stream and communicator handles, OS thread IDs, and mutex-serialized logger ordinals. Offline merging validates complete rank coverage against an independent pre-declared slot manifest and quotients out all ephemera into canonical logical abstractions. Root communicators match across ranks $[0, R)$ via session-keyed cryptographic bootstrap token correlation without logging raw credentials, while derived \texttt{Split} communicators resolve inductively from parent occurrence, color, and key ordering. Canonical process identity derives strictly from validated \texttt{(rank\_signature, communicator\_membership)} tuples rather than hostnames, shard filenames, or assumed launcher global ranks, preventing misidentification in symmetric multi-dimensional parallel layouts.

To avoid fabricating false causal edges from logger arrival timestamps across concurrent host threads, each call records its per-thread ordinal, explicit or implicit group ownership, per-communicator sequence number, and half-open host execution interval $[\text{entry}, \text{terminal})$. Two calls on distinct threads are causally ordered if and only if $\text{end}_1 < \text{begin}_2$. Within each proven lifetime scope, observed memory intervals merge into connected overlapping components to recover logical buffer regions, relative byte offsets, in-place aliasing (including rank-strided in-place \texttt{AllGather} and \texttt{ReduceScatter}), minimum backing extents, and power-of-two alignment congruences without retaining tensor payloads or publishing virtual addresses. Planner-relevant buffer properties such as allocator kind and registration status are recorded in an explicit memory contract where every attribute is typed as \texttt{Known(value, basis)} or \texttt{Unknown}, and repeated call signatures factor losslessly into canonical templates. Finally, anti-contamination stratification splits the merged trace $\mathcal{T}$ into workload-specified \emph{common semantics} and capture-build \emph{baseline observations} (kept solely for audit), ensuring Stage~3 consumes only common semantics so Build~$A$'s runtime choices never bias Build~$B$'s planning.

\subsection{Stage 3: Native No-Launch Plan Replay}
\label{sec:stage3}

Stage~3 consumes the common semantics from $\mathcal{T}$, a qualified candidate build ($B_{\text{subj}}, B_{\text{probe}}$), and a declared rank-to-device placement, then executes the candidate build's real native host planner across all ranks to produce a pointer-free plan artifact. Comparing builds $A$ and $B$ runs two independent replay sessions sharing zero runtime state.

\paragraph{Execution Cohort Graph and Causal Determinacy.}
Before launching workers, Stage~3 compiles $\mathcal{T}$ into a deterministic \emph{Execution Cohort Schedule}. Rank-local call bindings belong to process-local execution owners, either an explicit group potentially spanning multiple communicators or an ungrouped implicit call. Connected components of owners sharing any collective call ID form synchronized \emph{Execution Cohorts}: if one rank groups calls across two communicators, all participating ranks of both communicators synchronize in that cohort, while duplicate \texttt{(comm, rank)} targets within a single cohort fail closed. Directed edges between cohorts derive solely from per-thread program order and proven cross-thread terminal-before-entry communicator handoffs. Stage~3 computes a canonical topological order (rejecting cycles) and verifies that for every \texttt{(process, comm)} pair, adjacent cohorts touching that communicator are connected by a directed causal path, guaranteeing deterministic per-communicator state evolution while rejecting unserialized concurrent multi-thread communicator access.

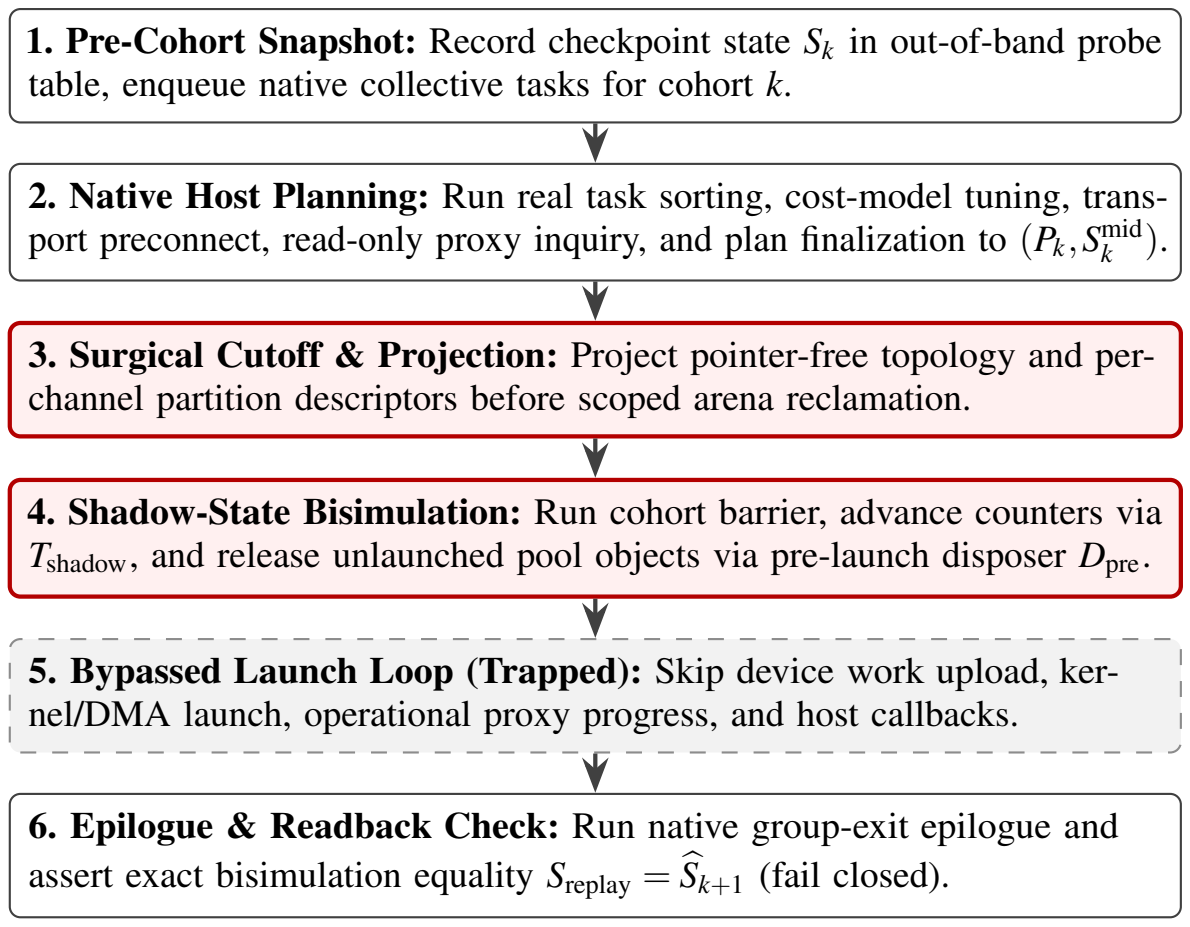
\begin{figure}[t]
\centering
\begin{tikzpicture}[
  node distance=0.26cm and 0.25cm,
  stepbox/.style={rectangle, draw=black!75, rounded corners=2pt, fill=white, align=left, font=\scriptsize, text width=7.5cm, inner sep=3.5pt},
  cutbox/.style={rectangle, draw=red!70!black, thick, rounded corners=2pt, fill=red!6, align=left, font=\scriptsize, text width=7.5cm, inner sep=3.5pt},
  skipbox/.style={rectangle, draw=black!45, dashed, rounded corners=2pt, fill=gray!10, align=left, font=\scriptsize, text width=7.5cm, inner sep=3.5pt},
  arr/.style={->, >=Stealth, thick, draw=black!75}
]
  \node[stepbox] (p1) {\textbf{1. Pre-Cohort Snapshot:} Record checkpoint state $S_k$ in out-of-band probe table, enqueue native collective tasks for cohort $k$.};
  \node[stepbox, below=of p1] (p2) {\textbf{2. Native Host Planning:} Run real task sorting, cost-model tuning, transport preconnect, read-only proxy inquiry, and plan finalization to $(P_k, S_k^{\text{mid}})$.};
  \node[cutbox, below=of p2] (p3) {\textbf{3. Surgical Cutoff \& Projection:} Project pointer-free topology and per-channel partition descriptors before scoped arena reclamation.};
  \node[cutbox, below=of p3] (p4) {\textbf{4. Shadow-State Bisimulation:} Run cohort barrier, advance counters via $T_{\text{shadow}}$, and release unlaunched pool objects via pre-launch disposer $D_{\text{pre}}$.};
  \node[skipbox, below=of p4] (p5) {\textbf{5. Bypassed Launch Loop (Trapped):} Skip device work upload, kernel/DMA launch, operational proxy progress, and host callbacks.};
  \node[stepbox, below=of p5] (p6) {\textbf{6. Epilogue \& Readback Check:} Run native group-exit epilogue and assert exact bisimulation equality $S_{\text{replay}} = \widehat{S}_{k+1}$ (fail closed).};

  \draw[arr] (p1) to (p2);
  \draw[arr] (p2) to (p3);
  \draw[arr] (p3) to (p4);
  \draw[arr] (p4) to (p5);
  \draw[arr] (p5) to (p6);
\end{tikzpicture}
\caption{Surgical pre-launch cutoff and shadow-state bisimulation window executed for each cohort during Stage~3 plan replay.}
\label{fig:cutoff}
\vspace{-4pt}
\end{figure}

\paragraph{Two-Phase Planner/Launch Split and Surgical Cutoff.}
A collective runtime processes each cohort $k$ through a two-phase state transition over communicator and planner state $S$:
\begin{equation}
\label{eq:split}
S_k \xrightarrow{\ \text{Plan}(\text{cohort}_k)\ } (P_k, S_k^{\text{mid}}) \xrightarrow{\ \text{Launch}(P_k)\ } S_{k+1}
\end{equation}
Stock graph-simulation interfaces stop before $\text{Plan}$ materializes finalized kernel plans and work partitions, while running $\text{Launch}(P_k)$ requires full workload memory and payload transfers. As shown in Figure~\ref{fig:cutoff}, \sys{} cuts native execution precisely at $(P_k, S_k^{\text{mid}})$. Native code executes task sorting, aggregation, cost-model tuning, transport preconnect, read-only proxy inquiry, and plan finalization across every communicator in the intra-process clique, then halts strictly before stream/event launch preparation, device work upload, operational proxy submission, host callbacks, or kernel launches. Replay workers materialize only deduplicated temporary device buffers matching exact trace alignment congruences and allocator contracts, explicitly handling zero-count calls, audited in-place singleton identities ($R=1$), empty groups, and batched initialization broadcasts without state gaps.

\paragraph{Canonical Plan Projection and Pointer Erasure.}
Before the planner's scoped memory arena is reclaimed, Stage~3 projects native structures into two pointer-free descriptor families. Per-rank initialization and topology descriptors record placement bijections, device compute capabilities, active topology graphs with link bandwidth and latency parameters, per-channel Ring rank permutations, per-channel Tree parent and ordered-children slots (with global \texttt{root\_rank} resolved across ranks via minimal out-of-band integer exchange), complete \texttt{collective $\times$ algorithm $\times$ protocol} cost-model tables, planner capacity limits, and capability flags. Per-plan execution descriptors record active channels, thread geometry, work-storage mode, symbolic dispatch identity, task-to-work mappings, native datatype and operator parameters, exact per-channel element partitions (logical offset, element count, chunk size, loop count, and tail count), verified transport and read-only proxy intentions, and stream completion obligations. All virtual addresses, function pointers, stream handles, and internal struct pointers are erased and replaced with canonical logical identifiers.

\paragraph{Shadow-State Bisimulation and No-Launch Safety.}
Skipping $\text{Launch}(P_k)$ in multi-step workloads would leave planner-visible communicator state out of sync for cohort $k+1$, while invoking stock post-launch cleanup on unlaunched plans is invalid. \sys{} maintains multi-step continuity by partitioning all communicator and planner state into four disjoint field families summarized in Table~\ref{tab:bisim_state}. After projection, shadow transition $T_{\text{shadow}}$ advances post-launch counter families using the exact transition formulas of ordinary execution, while pre-launch disposer $D_{\text{pre}}$ detaches unlaunched plans, returns proxy, task, network-handle, and plan descriptors to native memory pools, and resets planner containers without invoking post-launch cleanup paths. After the native group-exit epilogue, Stage~3 reads back actual state and asserts exact projection equality $S_{\text{replay}} = \widehat{S}_{k+1}$ against the predicted post-launch state, failing closed on any drift.

\begin{table}[t]
\centering
\caption{Disjoint communicator state families partitioned for Stage~3 shadow-state bisimulation.}
\label{tab:bisim_state}
\footnotesize
\setlength{\tabcolsep}{3.5pt}
\begin{tabular}{@{}p{2.2cm}p{2.9cm}p{2.5cm}@{}}
\toprule
\textbf{State Family} & \textbf{Representative Fields} & \textbf{Replay Action} \\
\midrule
Invariant / preserved & Transport connections, FIFO state, persistent refs & Preserved intact across cohorts \\
Planner-ephemeral & Task sorters, peer/work/plan queues, WIP batches & Reset and returned by $D_{\text{pre}}$ \\
Post-launch counters & Collective/proxy op counters, seq numbers, profiler counts & Advanced via $T_{\text{shadow}}$ formulas \\
Scope-exit epilogue & Scoped memory stack, reclaim counter, group links & Restored by native epilogue + readback \\
\bottomrule
\end{tabular}
\vspace{-4pt}
\end{table}

Three-layer defense in depth guarantees zero launch side effects: structural control-flow bypass of the launch loop, inline forbidden-operation traps on all device-upload, operational-proxy, callback, stream-launch, and payload-transfer paths paired with an observation ledger, and deterministic cryptographic canary bytes seeded into materialized device buffers prior to communicator initialization and verified intact before teardown. If any rank encounters an unsupported capability during multi-rank replay, an asynchronous session-wide early-stop marker terminates blocked sibling ranks within a short grace window, suppressing induced sibling aborts during offline merge so the true root cause surfaces cleanly.

\subsection{Stage 4: Periodic Reduction IR and Two-Tier Proving}
\label{sec:stage4}

Stage~4 executes entirely offline in host CPU memory. It loads $\mathcal{T}$, $P_A$, $P_B$, $\mathcal{M}_A$, and $\mathcal{M}_B$ once, verifies cryptographic cross-artifact bindings and full model self-reconstruction, lowers selected calls into compressed periodic reduction artifacts, computes common refinements, and discharges formal equivalence.

\paragraph{Content-Addressed Periodic Reduction IR.}
Our Reduction IR captures exact bit-level reduction provenance while quotienting out transport, channel, and scheduling noise. Each primitive semantic specification $\pi$ is content-addressed from its exact arithmetic attributes: binary operation, storage, compute, and result datatypes, rounding mode, input and output subnormal modes (\texttt{preserve} versus \texttt{flush\_to\_signed\_zero}), disabled fast-math flags, NaN and signed-zero rules, and per-invocation operand domain (\texttt{finite\_only}). Ordered binary reduction DAGs are defined as:
\begin{equation}
\label{eq:ir}
e \ ::=\ \mathsf{Input}(r) \ \mid\ \mathsf{Reduce}_{\pi}(e_{\text{left}}, e_{\text{right}})
\end{equation}
where $0 \le r < R$. Embedding child order $(e_{\text{left}}, e_{\text{right}})$ and primitive specification $\pi$ in the content hash while excluding provenance metadata makes node-ID equality coincide with exact ordered-DAG and bit-semantic isomorphism, automatically deduplicating shared sub-expressions across channels and calls. Each lowered operation maps logical output elements $[0, N)$ to DAG roots via compressed periodic tuples $\langle \text{low}, \text{len}, \text{stride}, \text{repeat}, \text{root} \rangle$ ($\text{stride} \ge \text{len} \ge 1$, $\text{repeat} \ge 1$) denoting:
\begin{equation}
\label{eq:periodic}
\bigcup_{i=0}^{\text{repeat}-1} \bigl[\text{low} + i \cdot \text{stride},\ \text{low} + i \cdot \text{stride} + \text{len}\bigr)
\end{equation}
Output tables are shared across ranks when all output ranks receive identical values (as in \texttt{AllReduce}), while the validator and refinement engine natively support heterogeneous per-rank output tables (\texttt{per\_rank\_outputs}). Every lowered operation enforces DAG acyclicity and bounded depth, exact source-rank conservation (each rank $0 \dots R-1$ appears as a leaf exactly once per root), canonical coalescing of contiguous and adjacent equal-root spans, and \emph{non-expanding domain coverage} proving gap-free, overlap-free coverage of $[0, N)$ without unrolling \texttt{repeat}. Contiguous spans advance the coverage cursor by $\text{repeat} \cdot \text{len}$ in $O(1)$, and consecutive descriptors sharing $(\text{stride}, \text{repeat})$ at the cursor are checked to partition only the first period $[\text{base}, \text{base}+\text{stride})$ before advancing by $\text{repeat} \cdot \text{stride}$ via translation invariance in $O(K_{\text{tiles}})$.

\paragraph{Symbolic Schedule Lowering ($O(1)$ in Tensor Length).}
Lowering combines Stage~3's per-channel partitions and topologies with $\mathcal{M}_B$'s audited device rules. Protocol operand-direction inversion is modeled explicitly: low-latency protocols (\texttt{LL}, \texttt{LL128}) emit $\mathsf{Reduce}_{\pi}(e_{\text{incoming}}, e_{\text{local}})$, whereas bulk protocols (\texttt{Simple}) emit $\mathsf{Reduce}_{\pi}(e_{\text{local}}, e_{\text{incoming}})$. For a Ring cycle $c[0 \dots R-1]$ over channel partition $(\text{low}, M, C)$ with full loop span $L = R \cdot C$, each ring slot $p \in [0, R)$ folds the $R$-step reduce-scatter chain $c[(p+1)\bmod R] \to \dots \to c[p]$ into root $\rho_p$, emitting $R$ periodic body descriptors (\texttt{stride} $= L$, \texttt{repeat} $= \lfloor M / L \rfloor$) plus at most $R$ 16-byte-aligned single-shot tail descriptors reusing $\rho_p$, requiring only $O(R^2)$ nodes and at most $2R$ descriptors per channel ($O(1)$ in $N$). For a validated spanning Tree rooted at $r_{\text{root}}$, postorder traversal folds $\mathsf{Input}(r)$ with child subtrees strictly in native child-slot order under the protocol's operand direction, broadcasting $\rho = \text{subtree}(r_{\text{root}})$ into 1 coalesced contiguous descriptor and $2R-1$ nodes per channel.

To see why exact operand direction and child-slot ordering matter, consider a 4-rank Ring cycle $[0, 1, 2, 3]$ at slot $p=3$. Under the bulk \texttt{Simple} protocol, rank~1 accumulates its local value on the left with incoming rank~0 on the right, producing $\mathsf{Reduce}_{\pi}(\mathsf{Input}(1), \mathsf{Input}(0))$, and subsequent hops fold into:
\[
\begin{aligned}
e_{\text{Simple}} = \mathsf{Reduce}_{\pi}\bigl(&\mathsf{Input}(3),\ \mathsf{Reduce}_{\pi}\bigl(\mathsf{Input}(2), \\
&\mathsf{Reduce}_{\pi}(\mathsf{Input}(1), \mathsf{Input}(0))\bigr)\bigr)
\end{aligned}
\]
Switching the same ring cycle to \texttt{LL} or \texttt{LL128} places the incoming peer operand on the left at every hop, producing:
\[
\begin{aligned}
e_{\text{LL}} = \mathsf{Reduce}_{\pi}\bigl(&\mathsf{Reduce}_{\pi}\bigl(\mathsf{Reduce}_{\pi}(\mathsf{Input}(0), \mathsf{Input}(1)), \\
&\mathsf{Input}(2)\bigr),\ \mathsf{Input}(3)\bigr)
\end{aligned}
\]
Although both expressions sum the exact same four ranks over the same physical ring, the two binary trees have opposite associativity and evaluate to different IEEE-754 bit patterns on finite inputs containing large-magnitude cancellations. Even within a single protocol, permuting two child slots of a binary tree node or shifting the ring start rank $c[(p+1)\bmod R]$ alters the parenthesization tree. Modeling these schedules symbolically lets Stage~4 preserve every bit-level rounding boundary while keeping IR size independent of tensor length $N$.

\begin{figure}[t]
\centering
\begin{tikzpicture}[
  node distance=0.28cm and 0.35cm,
  blk/.style={rectangle, draw=black!75, rounded corners=2pt, fill=white, align=center, font=\scriptsize, inner sep=3.5pt},
  dec/.style={rectangle, draw=blue!65!black, rounded corners=2pt, fill=blue!5, align=center, font=\scriptsize, inner sep=3.5pt},
  outb/.style={rectangle, draw=green!50!black, rounded corners=2pt, fill=green!6, align=center, font=\scriptsize, inner sep=3.5pt},
  arr/.style={->, >=Stealth, thick, draw=black!75}
]
  \node[blk, text width=3.4cm] (pa) {Build $A$ Periodic Outputs $\mathcal{P}_A$};
  \node[blk, right=0.45cm of pa, text width=3.4cm] (pb) {Build $B$ Periodic Outputs $\mathcal{P}_B$};
  \node[dec, below=0.35cm of $(pa.south)!0.5!(pb.south)$, text width=7.3cm] (align) {\textbf{Compressed Block Alignment:} Trim uniform spans, shift period phase, unroll at most 1 partial boundary period at cursor};
  \node[blk, below=0.32cm of align, text width=7.3cm] (lcm) {\textbf{LCM Common Refinement ($\mathcal{P}_A \sqcap \mathcal{P}_B$):} Sweep 1 period $[0, \operatorname{lcm}(P_A, P_B))$, emit compressed tiles with $\text{repeat} = \lfloor \text{span} / \operatorname{lcm}(P_A, P_B) \rfloor$};
  \node[dec, below=0.32cm of lcm, text width=7.3cm] (dedup) {\textbf{Root-Pair Deduplication:} Collapse millions of elements into unique $(\text{root}_A, \text{root}_B)$ pairs + exact root-to-mismatch provenance};
  \node[outb, below=0.32cm of dedup, text width=3.45cm, xshift=-1.92cm] (t1) {\textbf{Tier 1:} Structural DAG\\Induction ($O(|E|)$, zero SMT)};
  \node[outb, below=0.32cm of dedup, text width=3.45cm, xshift=1.92cm] (t2) {\textbf{Tier 2:} \texttt{QF\_FP} SMT +\\Pure-Integer Evaluator};

  \draw[arr] (pa) to (align);
  \draw[arr] (pb) to (align);
  \draw[arr] (align) to (lcm);
  \draw[arr] (lcm) to (dedup);
  \draw[arr] (dedup) to (t1);
  \draw[arr] (dedup) to (t2);
\end{tikzpicture}
\caption{Compressed periodic LCM refinement and two-tier equivalence proving pipeline in Stage~4.}
\label{fig:refinement}
\vspace{-4pt}
\end{figure}
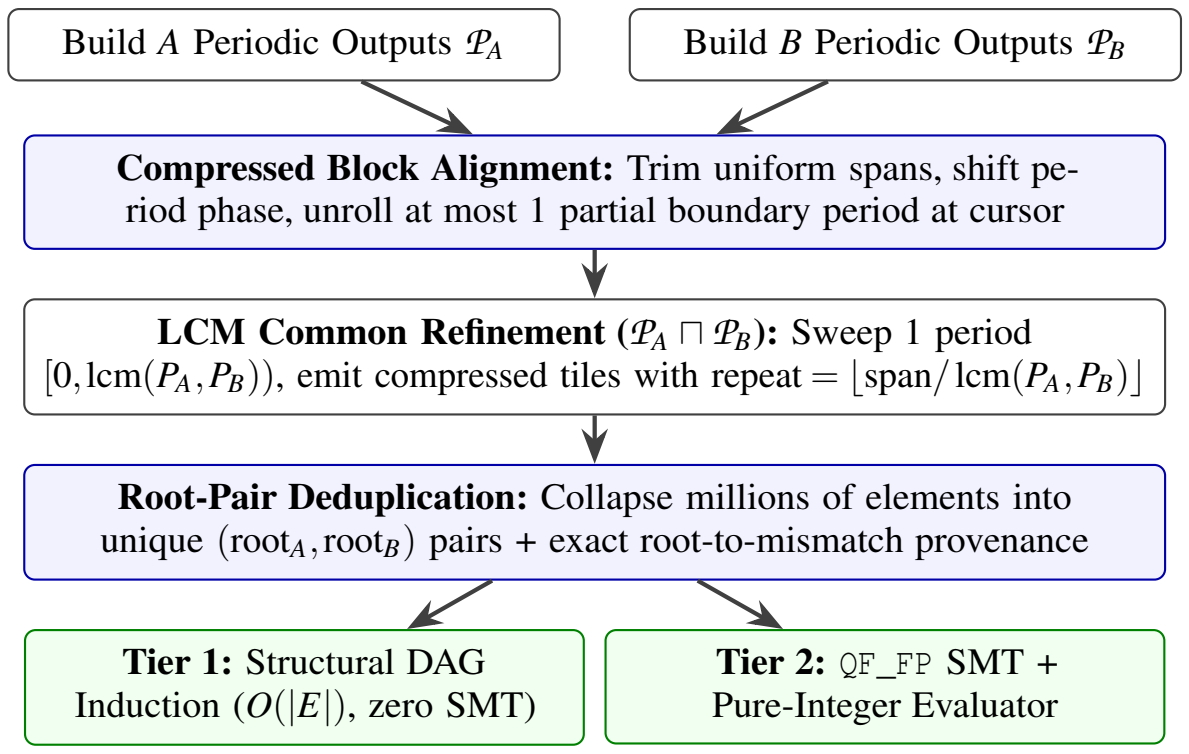

\paragraph{Compressed Periodic Common Refinement and Localization.}
When builds $A$ and $B$ partition $[0, N)$ with different algorithms, channel counts, or chunk sizes, Stage~4 computes their exact common refinement $\mathcal{P}_A \sqcap \mathcal{P}_B$ directly over compressed periodic blocks, as illustrated in Figure~\ref{fig:refinement}. When the sweep cursor falls mid-period inside a block, at most one partial leading period splits into individual tiles while remaining periods stay compressed. Overlapping periodic blocks with periods $P_A, P_B$ sweep once over $[0, \operatorname{lcm}(P_A, P_B))$ within an explicit segment budget and emit compressed tiles with $\text{repeat} = \lfloor \text{span} / \operatorname{lcm}(P_A, P_B) \rfloor$. Structurally distinct segments group by unique $(\text{root}_A, \text{root}_B)$ pair, collapsing tens of millions of diverging element positions sharing the same two trees into one formal obligation with a deterministic minimal representative index and covered-element count. For each mismatch group, Stage~4 records pinpoint diagnostic provenance: collective call ID, representative output rank and span, exact \texttt{left}/\texttt{right} traversal path from root to the first differing node pair, mismatch class (\texttt{input\_rank\_mismatch}, \texttt{primitive\_mismatch}, or \texttt{node\_kind\_mismatch}), and plan/model evidence identifiers.

\paragraph{Two-Tier Proving and Pure-Integer Witness Verification.}
Tier~1 applies preorder traversal with transactional node-pair memoization to verify leaf-rank and primitive-specification identity. When all refined segments are structurally isomorphic, equivalence discharges immediately (\texttt{StructuralInduction}) in linear time without invoking SMT. Tier~2 encodes each unique mismatch group into quantifier-free IEEE-754 floating-point logic (\texttt{QF\_FP})~\cite{rummer2010fp,brain2015automating} over shared rank variables $x_0, \dots, x_{R-1}$ with postorder DAG sharing. Every reachable $\mathsf{Reduce}_{\pi}(u, v)$ node asserts finiteness ($\neg\text{isNaN} \land \neg\text{isInfinite}$) on both operands $u$ and $v$, constraining all leaf inputs and intermediate sums while leaving the final root unconstrained so root overflow to $\pm\infty$ is permitted and compared (since $R \ge 2$, \texttt{NaN} is unreachable at both roots). After applying subnormal policy and RNE addition, the query asserts bit-level inequality $(\text{res}_A \neqbits \text{res}_B)$, distinguishing \texttt{+0.0} from \texttt{-0.0} and $+\infty$ from $-\infty$. Every candidate \texttt{SAT} assignment is re-evaluated from raw input bit-vectors in an independent pure-integer software reference evaluator using arbitrary-precision integer mantissa alignment, explicit subnormal scaling, and IEEE-754 RNE tie-to-even rounding, certifying domain satisfaction, exact bit agreement with solver outputs, and output bit inequality without trusting the solver or host CPU FPU. Standalone report validation deterministically replays refinement, grouping, and witness evaluation.

\subsection{Soundness Composition and Generality}
\label{sec:soundness}

A top-level \texttt{ReductionEquivalent} verdict rests on four closed soundness obligations: complete rank coverage, quiescent teardown, and uncontaminated trace quotienting in Stage~2, verified $B_{\text{subj}} \equiv B_{\text{probe}}$ parity, zero launch side effects, and exact shadow-state bisimulation ($S_{\text{replay}} = \widehat{S}_{k+1}$) in Stage~3, self-reconstructing build models $\mathcal{M}_B$ bound to gap-free, rank-conserving periodic IRs in Stages~1 and~4, and exact compressed refinement discharged by structural induction or \texttt{UNSAT} across all mismatch groups in Stage~4.

Each selected call executes in an isolated per-operation resource pool so unmodeled sibling calls or single-call budget overflows mark only that call \texttt{Unsupported} or \texttt{Inconclusive} without discarding proofs for other calls. Across all selected calls, the report verdict follows a strict total priority lattice:
\begin{equation}
\label{eq:lattice}
\begin{aligned}
\mathtt{InvalidComparison} &\succ \mathtt{ReductionNotEquivalent} \\
\succ \mathtt{Inconclusive} &\succ \mathtt{Unsupported} \\
&\succ \mathtt{ReductionEquivalent}
\end{aligned}
\end{equation}
Within any call, if an SMT query times out or returns \texttt{UNKNOWN}, Stage~4 continues searching remaining mismatch groups so a validated \texttt{SAT} counterexample still promotes the verdict to \texttt{ReductionNotEquivalent}. \texttt{ReductionEquivalent} is emitted if and only if comparison premises match and every selected call in scope is proven equivalent.

\paragraph{Architectural Generality.}
\sys{}'s four-stage pipeline, periodic Reduction IR, and two-tier prover generalize across collectives, datatypes, schedules, and stacks. Stages~2 and~3 already capture and replay \texttt{ReduceScatter}, \texttt{Reduce}, \texttt{AllGather}, and \texttt{Broadcast} across 10 datatypes and 4 operators, and Stage~4's refinement engine natively supports heterogeneous \texttt{per\_rank\_outputs} needed for rooted \texttt{Reduce} and partitioned \texttt{ReduceScatter}. Supporting BF16, FP16, FP8, FP64, exact integer reductions (\texttt{QF\_BV}), or scaled operators (\texttt{Avg}, \texttt{PreMulSum}) requires auditing compiler promotion rules in Stage~1 and pairing the corresponding SMT encoding with an exact integer software evaluator. Source-visible schedules such as \texttt{PAT} onboard directly via new periodic lowering rules, while hardware-opaque in-network reductions (NVLS, CollNet/SHARP~\cite{graham2016sharp,graham2020sharp}) fail closed unless backed by a deterministic hardware provider reduction-order contract. Porting the thin adapter layer to RCCL, HCCL, oneCCL, or MPI requires only a separable host-plan materialization boundary and auditable primitive arithmetic without unverified runtime JIT drift.

\section{Implementation}
\label{sec:impl}

We implemented \sys{} in approximately 47.6K lines of C/C++14, Python, declarative JSON schemas, and version adapters, completely decoupled from core NCCL source trees, PyTorch, Megatron-LM, and cluster job schedulers. Table~\ref{tab:impl_scope} summarizes the prototype's verified support boundaries and fail-closed exclusions.

\paragraph{Non-Intrusive Runtime Probes and Replay Driver ($\sim$16.8K LoC C/C++14).}
This native runtime layer implements OS-boundary compiler interception for Stage~1, lock-amortized asynchronous event recording with thread-local re-entrancy guards for Stage~2, and Stage~3's out-of-band pre-launch plan projection, shadow-state bisimulation, native pool disposal, inline no-launch guards, and compile-time struct-layout parity probes. A version-neutral multi-node replay driver loads target $B_{\text{subj}}$ and $B_{\text{probe}}$ libraries dynamically at runtime via \texttt{dlopen} rather than linking against a fixed NCCL revision, allowing one driver binary to replay traces across arbitrary qualified builds.

\paragraph{Layered Pure-Python Verification Pipeline ($\sim$22.8K LoC Python).}
The offline verifier is organized into three strictly unidirectional packages handling call-trace quotienting, cohort scheduling with replay validation, and build qualification paired with periodic Reduction IR lowering, compressed LCM refinement, SMT encoding, and pure-integer binary32 witness evaluation. Static JSON contracts generate shared C++ descriptor headers at build time so runtime probes and offline validators cannot drift in field semantics or serialization layout.

\paragraph{Interactive SMT Integration and Version Adapters ($\sim$7.9K LoC).}
Stage~4 drives Z3~\cite{demoura2008z3} as a managed interactive SMT-LIB2 subprocess using a two-stage protocol: it issues \texttt{check-sat} first and requests bit-vector \texttt{get-value} extraction only on \texttt{sat}, avoiding unnecessary model construction on \texttt{unsat} obligations. Queries share a cross-call formula cache keyed by content-addressed formula digest and monotonic wall-clock deadlines (defaulting to 30~s per query and 180~s total). Revision-specific NCCL hook anchors and state-family manifests live inside thin, exact-commit declarative adapters currently instantiated for two consecutive audited NCCL releases (\ncclA{} and \ncclB{}).

\begin{table}[t]
\centering
\caption{Instantiated prototype support boundaries in \sys{} on NVIDIA NCCL. All unmodeled paths fail closed with typed diagnostics.}
\label{tab:impl_scope}
\footnotesize
\setlength{\tabcolsep}{3pt}
\begin{tabular}{@{}p{1.65cm}p{3.2cm}p{2.75cm}@{}}
\toprule
\textbf{Stage / Axis} & \textbf{Verified in Prototype} & \textbf{Replay Context or Fail-Closed \texttt{Unsupported}} \\
\midrule
Revisions \& Targets & Audited NCCL \ncclA{}, \ncclB{}, single-target SM70+ native SASS, zero PTX & Unaudited commits, dirty trees, SM $<$ 70, legacy CUDA 11.2/11.3 split-tree \\
\midrule
Stage~2 Capture & 8 collectives, \texttt{Send}/\texttt{Recv}, groups, \texttt{Init}/\texttt{Split}/\texttt{Destroy}, \texttt{MemAlloc}/\texttt{Register} & One-sided RMA/Window, dynamic resize, graph simulation, \texttt{PreMulSum} \\
\midrule
Stage~3 Replay & \texttt{AllReduce}, \texttt{ReduceScatter}, \texttt{Reduce}, \texttt{AllGather}, \texttt{Broadcast}, 10 dtypes, 4 ops, Ring/Tree $\times$ LL/LL128/Simple, P2P/SHM/IB & \texttt{AlltoAll}, P2P, \texttt{Split}/nonblocking init, CUDA Graph, NVLS/CollNet/PAT, external plugins \\
\midrule
Stage~4 Prover & FP32 \texttt{AllReduce} ($R \ge 2$, \texttt{sum}), Ring/Tree $\times$ LL/LL128/Simple, IEEE-754 RNE, preserved subnormals & Non-FP32 dtypes, non-sum ops, singleton/planless calls, unmodeled algorithms (isolated per call) \\
\bottomrule
\end{tabular}
\vspace{-4pt}
\end{table}

\section{Evaluation}
\label{sec:eval}

We evaluate \sys{} on a production multi-node GPU cluster to test its ability to uncover topology-dependent reduction-order regressions (\S\ref{sec:eval_search}), attribute cross-version step-0 divergence in deterministic Megatron-LM training (\S\ref{sec:eval_megatron}), minimize online capture overhead while accelerating target-version verification (\S\ref{sec:eval_perf}), and scale independently of tensor length while respecting sound prototype boundaries (\S\ref{sec:eval_discussion}).

\subsection{Experimental Setup}
\label{sec:eval_setup}

All experiments execute on a 2-node cluster equipped with 8 NVIDIA Hopper GPUs per node (16 GPUs total, SM90 architecture). Each node exposes two NUMA domains (GPUs \texttt{0..3} on NUMA~0 and GPUs \texttt{4..7} on NUMA~1) with one local InfiniBand NIC attached per GPU. We compare two consecutive audited NCCL releases compiled as single-target SM90 native SASS builds with zero PTX fallback: \ncclA{} (abbreviated \texttt{V1}, corresponding to Build~$A$) and \ncclB{} (abbreviated \texttt{V2}, corresponding to Build~$B$). Stage~4 runs offline on host CPU driving Z3 with a 30~s per-query timeout and 180~s total budget.

End-to-end training validation runs Megatron-LM~\cite{narayanan2021megatron} under deterministic execution (\texttt{CUBLAS\_\allowbreak WORKSPACE\_\allowbreak CONFIG=:4096:8}, fixed random seed~7, disabled dropout and nondeterministic fusions, and FP32 gradient \texttt{AllReduce} via \texttt{--accumulate-\allowbreak allreduce-\allowbreak grads-\allowbreak in-\allowbreak fp32}) with DP=8, TP=1, PP=1 across two models: a 4-layer GPT model (hidden size 256, 3.75M FP32 gradient elements) and a 24-layer Qwen3.5-2B model (hidden size 2048, FFN 6144, 16 attention heads, 4 KV groups, vocabulary 248,320, 1.86B FP32 gradient elements).

\subsection{Topology-Aware Configuration Search}
\label{sec:eval_search}

\sys{}'s automated configuration search probes sysfs PCIe topology, NUMA affinity, switch occupancy, and local NIC presence on the 2-node Hopper cluster to deduplicate symmetric GPU subsets into four non-isomorphic candidate placements: \emph{Full} (8 GPUs/node, \texttt{0..7}, world size~16), \emph{Spread} (4 GPUs/node, \texttt{0,2,4,6}, deduplicating \texttt{1,3,5,7}), \emph{Compact} (4 GPUs/node, \texttt{0,1,2,3}, deduplicating \texttt{4,5,6,7}), and \emph{Paired Cross Group} (4 GPUs/node, \texttt{0,1,4,5}, deduplicating \texttt{2,3,6,7} and \texttt{1,2,5,6}). Each candidate is evaluated across four message sizes spanning four orders of magnitude: 64~KiB, 1~MiB, 16~MiB, and 128~MiB.

\begin{figure}[t]
\centering
\begin{tikzpicture}[
  eq/.style={rectangle, draw=green!50!black, fill=green!14, minimum width=1.42cm, minimum height=0.62cm, align=center, font=\scriptsize, inner sep=1pt},
  neq/.style={rectangle, draw=red!70!black, thick, fill=red!16, minimum width=1.42cm, minimum height=0.62cm, align=center, font=\scriptsize\bfseries, inner sep=1pt},
  hdr/.style={font=\scriptsize\bfseries, align=center},
  row/.style={font=\scriptsize\bfseries, anchor=east, align=right}
]
  \node[hdr] at (1.0, 2.75) {64 KiB};
  \node[hdr] at (2.5, 2.75) {1 MiB};
  \node[hdr] at (4.0, 2.75) {16 MiB};
  \node[hdr] at (5.5, 2.75) {128 MiB};

  \node[row] at (0.18, 2.1) {Full\\{\normalfont\tiny (16 GPU)}};
  \node[eq] at (1.0, 2.1) {\texttt{Eq}\\{\tiny Tier-1}};
  \node[eq] at (2.5, 2.1) {\texttt{Eq}\\{\tiny Tier-1}};
  \node[eq] at (4.0, 2.1) {\texttt{Eq}\\{\tiny Tier-1}};
  \node[eq] at (5.5, 2.1) {\texttt{Eq}\\{\tiny Tier-1}};

  \node[row, text=red!75!black] at (0.18, 1.4) {Spread\\{\normalfont\tiny (\texttt{0,2,4,6})}};
  \node[neq] at (1.0, 1.4) {\texttt{NEq*}\\{\normalfont\tiny 1 ULP (Exact)}};
  \node[neq] at (2.5, 1.4) {\texttt{NEq*}\\{\normalfont\tiny 1 ULP (Exact)}};
  \node[neq] at (4.0, 1.4) {\texttt{NEq*}\\{\normalfont\tiny 2016 ULP (Exact)}};
  \node[neq] at (5.5, 1.4) {\texttt{NEq*}\\{\normalfont\tiny 2016 ULP (Exact)}};

  \node[row] at (0.18, 0.7) {Compact\\{\normalfont\tiny (\texttt{0..3})}};
  \node[eq] at (1.0, 0.7) {\texttt{Eq}\\{\tiny Tier-1}};
  \node[eq] at (2.5, 0.7) {\texttt{Eq}\\{\tiny Tier-1}};
  \node[eq] at (4.0, 0.7) {\texttt{Eq}\\{\tiny Tier-1}};
  \node[eq] at (5.5, 0.7) {\texttt{Eq}\\{\tiny Tier-1}};

  \node[row] at (0.18, 0.0) {Paired\\{\normalfont\tiny (\texttt{0,1,4,5})}};
  \node[eq] at (1.0, 0.0) {\texttt{Eq}\\{\tiny Tier-1}};
  \node[eq] at (2.5, 0.0) {\texttt{Eq}\\{\tiny Tier-1}};
  \node[eq] at (4.0, 0.0) {\texttt{Eq}\\{\tiny Tier-1}};
  \node[eq] at (5.5, 0.0) {\texttt{Eq}\\{\tiny Tier-1}};
\end{tikzpicture}
\caption{Visual verdict heatmap across four non-isomorphic GPU placements and four message sizes on 2 nodes $\times$ 8 Hopper GPUs (NCCL \ncclA{} vs. \ncclB{}). Green cells (\texttt{Eq}) discharge via Tier-1 structural induction with zero SMT calls, while red cells (\texttt{NEq*}) isolate divergence exclusively to \emph{Spread} with 100\% bit-exact GPU witness reproduction.}
\label{fig:config_heatmap}
\vspace{-4pt}
\end{figure}

\begin{figure}[t]
\centering
\begin{tikzpicture}
\begin{axis}[
  ybar stacked,
  width=0.47\textwidth,
  height=4.0cm,
  bar width=16pt,
  ylabel={Wall Time (seconds)},
  symbolic x coords={Full, Spread, Compact, Paired},
  xtick=data,
  ymin=0, ymax=238,
  legend style={at={(0.5,1.03)}, anchor=south, legend columns=4, font=\scriptsize, draw=none},
  tick label style={font=\scriptsize},
  label style={font=\scriptsize},
  enlarge x limits=0.18,
  ymajorgrids=true,
  grid style=dashed
]
\addplot[fill=blue!45!white, draw=black!70] coordinates {(Full,36.34) (Spread,27.96) (Compact,23.45) (Paired,31.45)};
\addplot[fill=cyan!55!white, draw=black!70] coordinates {(Full,69.84) (Spread,52.33) (Compact,37.64) (Paired,54.80)};
\addplot[fill=orange!65!white, draw=black!70] coordinates {(Full,6.62) (Spread,44.89) (Compact,2.04) (Paired,3.82)};
\addplot[fill=red!60!white, draw=black!70] coordinates {(Full,0.0) (Spread,67.86) (Compact,0.0) (Paired,0.0)};
\node[font=\scriptsize\bfseries, anchor=south, fill=white, inner sep=1pt] at (axis cs:Full,115.5) {112.8s};
\node[font=\scriptsize\bfseries, anchor=south, fill=white, inner sep=1pt] at (axis cs:Spread,195.5) {193.0s};
\node[font=\scriptsize\bfseries, anchor=south, fill=white, inner sep=1pt] at (axis cs:Compact,65.5) {63.1s};
\node[font=\scriptsize\bfseries, anchor=south, fill=white, inner sep=1pt] at (axis cs:Paired,92.5) {90.1s};
\legend{Capture, Replay, Analyze, HW Verify}
\end{axis}
\end{tikzpicture}
\caption{Per-stage wall-clock breakdown of cluster configuration search across four non-isomorphic GPU placements (459.9~s total). Equivalent placements complete offline analysis in 2.0~s to 6.6~s with zero SMT invocations.}
\label{fig:search_timing}
\vspace{-4pt}
\end{figure}
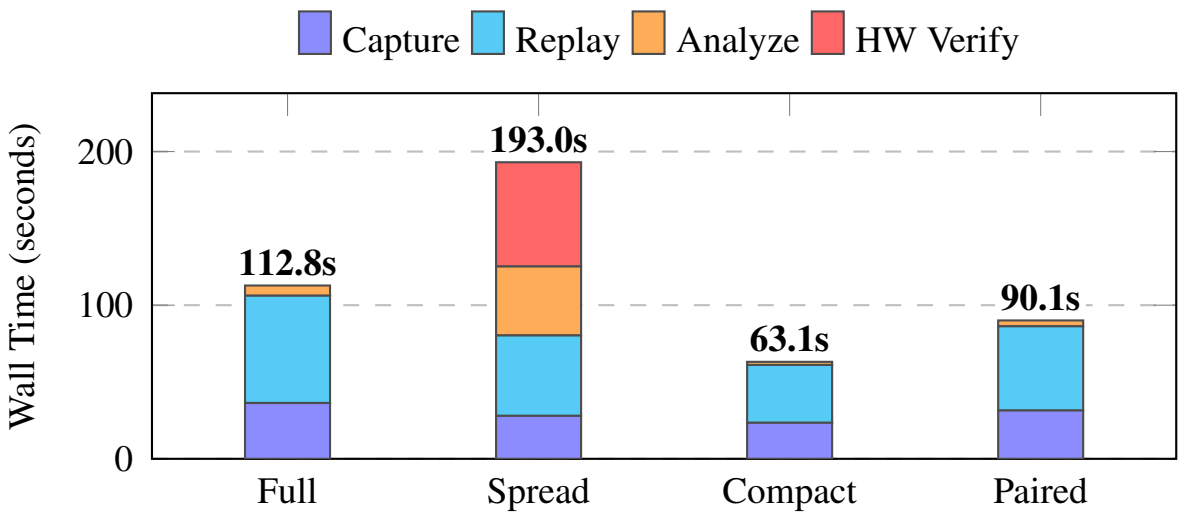

Figure~\ref{fig:config_heatmap} and Figure~\ref{fig:search_timing} visualize the verdict matrix and stage-by-stage timings across all 16 configurations, completing the full cluster sweep in 459.9~s (under 8 minutes). Divergence is strictly topology-specific: \emph{Full}, \emph{Compact}, and \emph{Paired Cross Group} all discharge as \texttt{ReductionEquivalent} across every message size via Tier-1 \texttt{StructuralInduction}, finishing offline analysis in 6.6~s, 2.0~s, and 3.8~s respectively with zero SMT invocations. Only the \emph{Spread} placement (\texttt{0,2,4,6}) diverges across NCCL \ncclA{} and \ncclB{}, failing equivalence at every tested size (44.9~s offline analysis and 67.9~s hardware verification). Standard pre-upgrade smoke tests run on a full 16-GPU node or a compact 4-GPU slice can pass completely while fractional spread-scheduled production jobs silently lose bitwise alignment.

Every solver-synthesized counterexample reproduces \emph{bit-for-bit} on real NVIDIA Hopper GPUs (4/4 exact matches). At 64~KiB (logical element 1,024) and 1~MiB (logical element 2,048), the two NCCL builds differ by 1~ULP (\texttt{0x4ca92fa5} vs. \texttt{0x4ca92fa4} and \texttt{0xdf91c41f} vs. \texttt{0xdf91c420}). At 16~MiB (element 262,144) and 128~MiB (element 2,097,152), cancellation across different reduction parenthesizations amplifies the gap to 2,016~ULPs (\texttt{0x55fe7820} vs. \texttt{0x55fe8000}). Scaling the message size 8$\times$ from 16~MiB (4.19M elements) to 128~MiB (33.55M elements) yields the exact same compressed periodic mismatch formula digest (\texttt{99f82883...}), letting Stage~4's cross-call cache reuse the validated witness instantaneously.

\paragraph{Anatomy of a Certified Counterexample.}
Inspecting the certified 16~MiB and 128~MiB witness shows how \sys{} turns an abstract reduction-order difference into a deterministic hardware reproducer. Z3 synthesizes eight finite binary32 inputs across ranks 0 through 7: \texttt{0xdd7ffd07}, \texttt{0xd2547000}, \texttt{0xd69757c0}, \texttt{0x5d8001e1}, \texttt{0x1a31d4a9}, \texttt{0x83ffff8a}, \texttt{0x16531c6e}, and \texttt{0x9a30d31c}. Rank~0 and rank~3 carry opposite-signed values of magnitude near $10^{18}$ while ranks~1 and~2 hold intermediate negative terms near $-10^{13}$, creating a catastrophic cancellation boundary where grouping rank~0 with rank~3 before versus after absorbing intermediate ranks changes the surviving mantissa bits. \sys{}'s pure-integer binary32 evaluator independently computes both lowered DAGs from those raw 32-bit words, confirming zero non-finite intermediate values and certifying outputs \texttt{0x55fe7820} for \ncclA{} and \texttt{0x55fe8000} for \ncclB{}. Loading those exact 8 words into the target element on real Hopper hardware under unmodified NCCL \ncclA{} and \ncclB{} reproduces \texttt{0x55fe7820} and \texttt{0x55fe8000} on every rank, giving developers a one-call reproducer rather than an opaque multi-step training drift.

\subsection{End-to-End Megatron-LM Verification}
\label{sec:eval_megatron}

\begin{figure*}[t]
\centering
\begin{tikzpicture}[
  ok/.style={circle, fill=green!55!black, inner sep=2.1pt},
  bad/.style={circle, fill=red!75!black, inner sep=2.1pt},
  lbl/.style={font=\scriptsize, anchor=east},
  hdr/.style={font=\scriptsize\bfseries}
]
  \node[hdr] at (2.35, 3.05) {(a) 8-Step Bitwise Alignment Across Workloads (DP=8, Spread)};
  \foreach \s in {0,1,2,3,4,5,6,7} {
    \node[font=\tiny\bfseries] at (0.85+\s*0.50, 2.62) {S\s};
  }
  \node[lbl] at (0.50, 2.15) {\textbf{V1/V1 \& V2/V2} (All 4 runs)};
  \foreach \s in {0,1,2,3,4,5,6,7} { \node[ok] at (0.85+\s*0.50, 2.15) {}; }
  \node[font=\tiny, anchor=west, text=green!45!black] at (4.72, 2.15) {Bit-identical};

  \node[lbl] at (0.50, 1.60) {GPT \texttt{run-001} (V1 vs V2)};
  \foreach \s in {0,1,2,3,4,5,6,7} { \node[bad] at (0.85+\s*0.50, 1.60) {}; }
  \node[font=\tiny, anchor=west] at (4.72, 1.60) {\texttt{call:982} (39.3s)};

  \node[lbl] at (0.50, 1.05) {GPT \texttt{run-002-det} (V1 vs V2)};
  \foreach \s in {0,1,2,3,4,5,6,7} { \node[bad] at (0.85+\s*0.50, 1.05) {}; }
  \node[font=\tiny, anchor=west] at (4.72, 1.05) {\texttt{call:0} (64.6s)};

  \node[lbl] at (0.50, 0.50) {GPT \texttt{gpt-run-001} (V1 vs V2)};
  \foreach \s in {0,1,2,3,4,5,6,7} { \node[bad] at (0.85+\s*0.50, 0.50) {}; }
  \node[font=\tiny, anchor=west] at (4.72, 0.50) {\texttt{call:1176} (11.2s)};

  \node[lbl] at (0.50, -0.05) {\textbf{Qwen3.5-2B} (1.86B elems)};
  \foreach \s in {0,1,2,3,4,5,6,7} { \node[bad] at (0.85+\s*0.50, -0.05) {}; }
  \node[font=\tiny, anchor=west] at (4.72, -0.05) {\texttt{call:227} (35.6s)};

  \node[ok] at (-0.65, -0.62) {};
  \node[font=\tiny, anchor=west] at (-0.50, -0.62) {Bit-identical (all 8 ranks)};
  \node[bad] at (2.15, -0.62) {};
  \node[font=\tiny, anchor=west] at (2.30, -0.62) {Divergent from Step 0 (8/8 ranks HW verified)};

  \draw[gray!50, dashed] (6.45, -0.80) to (6.45, 3.20);

  \node[hdr] (rhdr) at (10.35, 3.05) {(b) Certified IEEE-754 Witness Match (Qwen3.5-2B \texttt{call:227})};

  \node[rectangle, draw=black!70, fill=blue!6, rounded corners=2pt, text width=7.0cm, align=left, font=\scriptsize, inner sep=4pt, below=0.18cm of rhdr] (rbox1) {
    \textbf{Target Element:} Index \texttt{116,043,776} of \texttt{1,856,657,728}\\
    \textbf{Formal Verdict:} \texttt{ReductionNotEquivalent} (\texttt{ValidatedSatWitness})
  };

  \node[rectangle, draw=blue!60!black, fill=white, rounded corners=2pt, text width=7.0cm, align=left, font=\scriptsize, inner sep=4pt, below=0.18cm of rbox1] (rbox2) {
    \textbf{\ncclA{} (Pred.\,=\,GPU):} \texttt{0x55fe7820} (sign \texttt{0}, exp \texttt{171}, mant \texttt{7e7820})\\
    \textbf{\ncclB{} (Pred.\,=\,GPU):} \texttt{0x55fe8000} (sign \texttt{0}, exp \texttt{171}, mant \texttt{7e8000})
  };

  \node[rectangle, draw=red!70!black, fill=red!6, rounded corners=2pt, text width=7.0cm, align=left, font=\scriptsize, inner sep=4pt, below=0.18cm of rbox2] (rbox3) {
    \textbf{Mantissa Delta:} \texttt{0x7e0} (2,016 ULPs, finite abs diff $4.23 \times 10^9$)\\
    \textbf{Hardware Check:} Exact bit match on Rank 0, digest diff on 8/8 ranks
  };
\end{tikzpicture}
\caption{End-to-end deterministic Megatron-LM validation on Hopper GPUs (DP=8, Spread placement). (a) Same-version controls remain bit-identical across all 8 steps while cross-version runs diverge at step~0 on every GPT and Qwen3.5-2B trial. (b) \sys{} localizes the exact offending gradient element and predicts the divergent IEEE-754 bit patterns reproduced bit-for-bit on GPU hardware.}
\label{fig:megatron_alignment}
\vspace{-4pt}
\end{figure*}
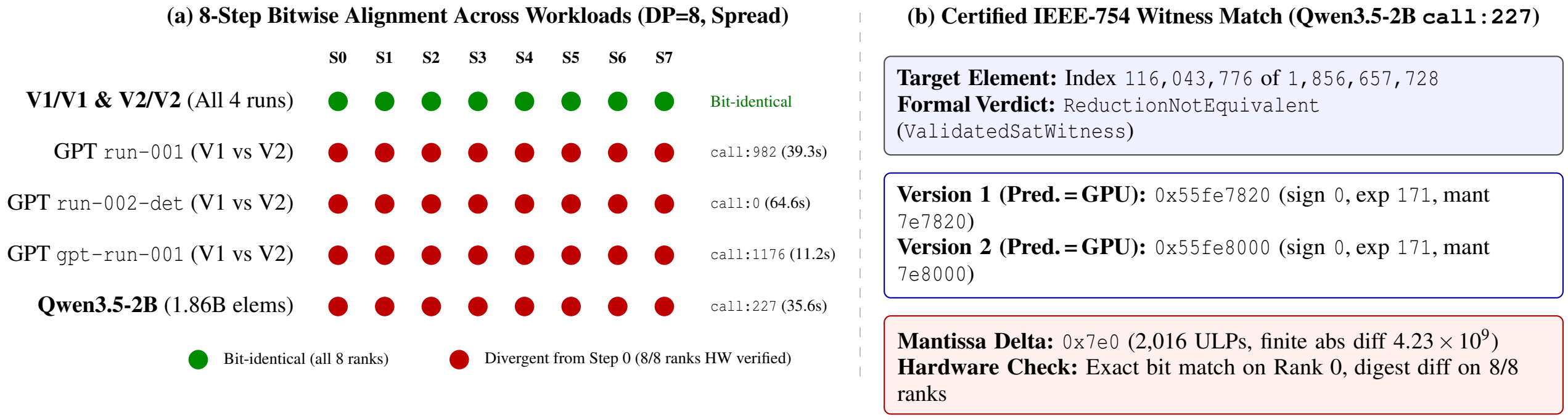

We evaluate \sys{} on full deterministic Megatron-LM training runs under the \emph{Spread} placement (\texttt{0,2,4,6} per node, DP=8, 8 training steps, two repetitions each on \ncclA{} and \ncclB{}) across three independent GPT runs (\texttt{run-001}, \texttt{run-002-det}, and \texttt{gpt-run-001}) and Qwen3.5-2B (\texttt{exp-run-001}). Figure~\ref{fig:megatron_alignment} visually summarizes the 8-step bitwise alignment outcomes, offline comparison latencies, and exact 32-bit IEEE-754 output bit flips verified across all 8 ranks.

Across all four workloads, same-version control pairs (\ncclA{} repeat~0 vs. repeat~1 and \ncclB{} repeat~0 vs. repeat~1) show zero parameter or gradient differences across all 8 steps and all 8 ranks, confirming deterministic external compute and clean causal attribution. Every cross-version pair diverges immediately at \emph{step~0}. Without inspecting training tensors or running model compute during verification, \sys{} analyzes the captured steps with zero unmapped calls, emits \texttt{ReductionNotEquivalent} backed by \texttt{ValidatedSatWitness}, and localizes the exact offending \texttt{AllReduce} call and representative logical element (element 116,043,776 of Qwen3.5-2B's 1.86B-element FP32 gradient bucket in \texttt{call:227}, and element 237,568 of GPT's 3.75M-element bucket in \texttt{call:1176}).

Independent same-input hardware execution confirms output digest divergence on all 8 ranks and reproduces the exact solver-predicted bit patterns on Hopper hardware: \texttt{0x55fe7820} versus \texttt{0x55fe8000} (finite absolute difference $4.23 \times 10^9$) in \texttt{run-001}, \texttt{gpt-run-001}, and Qwen3.5-2B \texttt{exp-run-001}, and \texttt{0xf7c3812d} versus \texttt{0xf7c3812c} in \texttt{run-002-det}. On \texttt{gpt-run-001}, replay finishes in 105.1~s versus 208.1~s of full training, offline comparison completes in 11.2~s, and hardware verification takes 42.3~s. Even on Qwen3.5-2B's 1.86B-element gradient reduction, Stage~4 offline comparison completes in 35.6~s on CPU.

\subsection{Capture Overhead and Plan-Replay Efficiency}
\label{sec:eval_perf}

To quantify production overhead and verification speedup, we benchmarked Qwen3.5-2B (\texttt{bench-run-002}, sequence length 2048, global batch size 32, DP=8, 2 warmup steps, 10 measured steady-state steps, 2 repetitions) across unmodified baseline training (\texttt{stock-V1}), online trace capture (\texttt{capture-V1}), full target-version re-training (\texttt{train-V2}), and \sys{}'s no-launch plan replay (\texttt{plan-replay-V2}).

\begin{figure}[t]
\centering
\begin{tikzpicture}
\begin{axis}[
  ybar=4.5pt,
  width=0.47\textwidth,
  height=3.8cm,
  bar width=13pt,
  ylabel={Step Time (seconds)},
  symbolic x coords={Mean, Median, p95},
  xtick=data,
  ymin=9.8, ymax=11.30,
  nodes near coords,
  nodes near coords style={font=\tiny\bfseries, fill=white, inner sep=0.8pt, yshift=1pt, /pgf/number format/fixed, /pgf/number format/precision=2},
  legend style={at={(0.5,1.03)}, anchor=south, legend columns=2, font=\scriptsize, draw=none},
  tick label style={font=\scriptsize},
  label style={font=\scriptsize},
  enlarge x limits=0.26,
  ymajorgrids=true,
  grid style=dashed
]
\addplot[fill=gray!55, draw=black!70] coordinates {(Mean,10.531) (Median,10.467) (p95,10.781)};
\addplot[fill=teal!65!white, draw=black!70] coordinates {(Mean,10.608) (Median,10.566) (p95,10.837)};
\legend{\texttt{stock-V1} (Unmodified), \texttt{capture-V1} (\sys{})}
\end{axis}
\end{tikzpicture}
\caption{Qwen3.5-2B steady-state step-time distribution under unmodified training versus \sys{} online capture (DP=8, 10 measured steps, 2 repetitions). Capture adds only +0.73\% mean (+77.1~ms) and +0.94\% median overhead with zero GPU memory increase.}
\label{fig:capture_overhead}
\vspace{-4pt}
\end{figure}
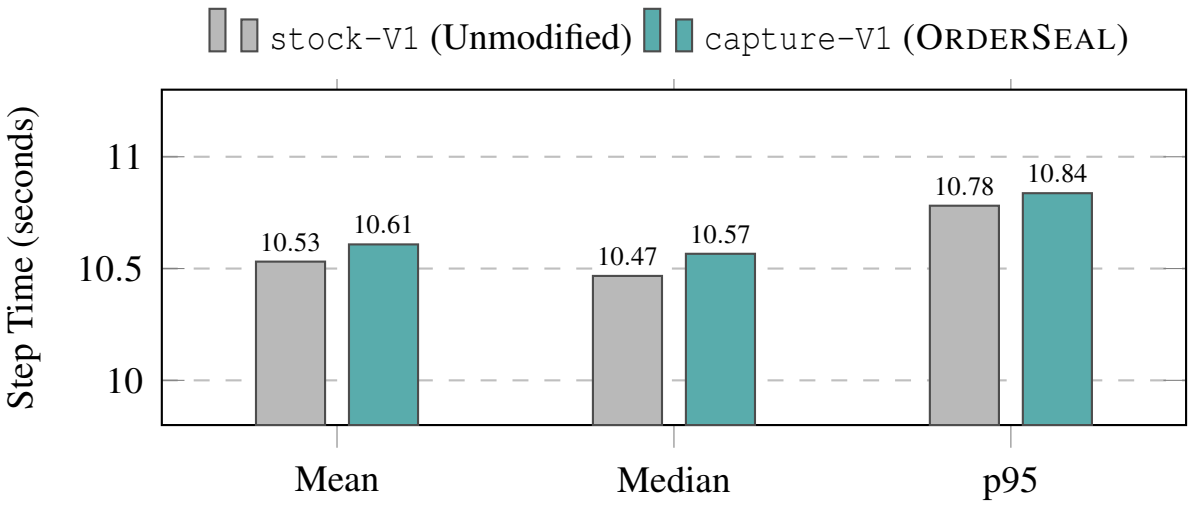

\paragraph{Online Capture Overhead.}
Figure~\ref{fig:capture_overhead} compares steady-state step-time distributions across mean, median, and p95 latency. \sys{}'s metadata-only asynchronous capture adds only 77.1~ms to a 10,531.2~ms training step, representing a \textbf{0.73\%} mean overhead (\textbf{0.94\%} median overhead, 10,565.6~ms vs. 10,466.8~ms) and virtually identical p95 tail latency (10,836.9~ms vs. 10,780.6~ms). Peak GPU memory does not rise (52,613~MiB vs. 52,766~MiB mean \texttt{nvidia-smi} peak, a -153~MiB variance within allocator jitter), confirming zero device memory allocations during capture. Across 3,549 recorded collective calls, raw per-rank shards occupy 19.13~MB total (\textbf{194.6~KiB/rank/step}) and compact offline into a 4.21~MB canonical trace in 27.0~s on CPU.

\begin{figure*}[t]
\centering
\begin{tikzpicture}
\begin{axis}[
  name=timeplot,
  ybar stacked,
  width=0.46\textwidth,
  height=4.3cm,
  bar width=26pt,
  ylabel={End-to-End Wall Time (s)},
  symbolic x coords={Re-train V2, Plan-Replay V2},
  xtick=data,
  ymin=0, ymax=220,
  legend style={at={(0.5,1.03)}, anchor=south, legend columns=3, font=\scriptsize, draw=none},
  tick label style={font=\scriptsize},
  label style={font=\scriptsize},
  enlarge x limits=0.4,
  ymajorgrids=true,
  grid style=dashed
]
\addplot[fill=blue!45!white, draw=black!70] coordinates {(Re-train V2,30.02) (Plan-Replay V2,4.86)};
\addplot[fill=cyan!60!white, draw=black!70] coordinates {(Re-train V2,141.24) (Plan-Replay V2,62.38)};
\addplot[fill=orange!65!white, draw=black!70] coordinates {(Re-train V2,11.66) (Plan-Replay V2,10.38)};
\node[font=\scriptsize\bfseries, anchor=south, fill=white, inner sep=1pt] at (axis cs:Re-train V2,185.5) {182.9s};
\node[font=\scriptsize\bfseries, text=blue!65!black, anchor=south, fill=white, inner sep=1pt] at (axis cs:Plan-Replay V2,80.5) {77.6s (2.36$\times$)};
\legend{Init / Setup, Loop / Runner, Teardown / Merge}
\end{axis}

\begin{axis}[
  at={($(timeplot.east)+(1.6cm,0)$)},
  anchor=west,
  ybar stacked,
  width=0.46\textwidth,
  height=4.3cm,
  bar width=26pt,
  ylabel={Peak GPU Memory per Rank (GiB)},
  symbolic x coords={Re-train V2, Plan-Replay V2},
  xtick=data,
  ymin=0, ymax=64,
  legend style={at={(0.5,1.03)}, anchor=south, legend columns=2, font=\scriptsize, draw=none},
  tick label style={font=\scriptsize},
  label style={font=\scriptsize},
  enlarge x limits=0.4,
  ymajorgrids=true,
  grid style=dashed
]
\addplot[fill=teal!65!white, draw=black!70] coordinates {(Re-train V2,6.93) (Plan-Replay V2,6.93)};
\addplot[fill=gray!55!white, draw=black!70] coordinates {(Re-train V2,44.59) (Plan-Replay V2,3.85)};
\node[font=\scriptsize\bfseries, anchor=south, fill=white, inner sep=1pt] at (axis cs:Re-train V2,52.3) {51.5 GiB (52,756 MiB)};
\node[font=\scriptsize\bfseries, text=teal!65!black, anchor=south, fill=white, inner sep=1pt] at (axis cs:Plan-Replay V2,11.6) {10.8 GiB (-79.1\%)};
\legend{Comm Buffers (72 regions), Model / Runtime State}
\end{axis}
\end{tikzpicture}
\caption{Target-version verification efficiency on Qwen3.5-2B (\texttt{bench-run-002}, DP=8). Left: \sys{}'s no-launch plan replay cuts end-to-end wall time from 182.9~s to 77.6~s (2.36$\times$ speedup, 57.6\% savings). Right: materializing only the 72 deduplicated communication buffer regions (7,091.5~MiB/rank) eliminates model parameters, activations, and optimizer state, slashing peak GPU memory from 52,756~MiB to 11,038~MiB (79.1\% reduction, 4.78$\times$ lower).}
\label{fig:replay_efficiency}
\vspace{-4pt}
\end{figure*}
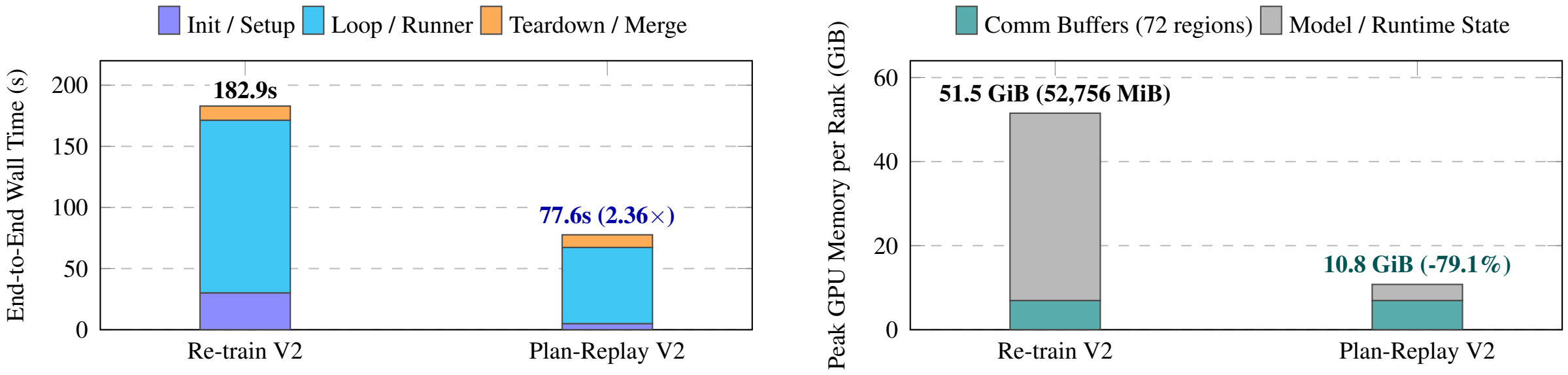

\paragraph{Plan-Replay Time and Memory Savings.}
Figure~\ref{fig:replay_efficiency} breaks down end-to-end wall time and per-GPU peak memory for no-launch plan replay versus target-version re-training. Full re-training (\texttt{train-V2}) requires 182.9~s wall time (30.0~s initialization, 141.2~s training loop, and 11.7~s teardown) and peaks at 52,756~MiB per GPU (47,367.6~MiB PyTorch allocated, 49,994.0~MiB reserved). \texttt{plan-replay-V2} completes end-to-end in \textbf{77.6~s} (4.9~s cohort setup, 62.4~s multi-node replay runner, and 10.4~s artifact merge producing a 38.1~MB plan artifact), delivering a \textbf{2.36$\times$ end-to-end speedup} (57.6\% wall-clock reduction) and a 2.26$\times$ speedup comparing the replay runner directly to the training loop (2.93$\times$ against total training wall time). Materializing only the 72 deduplicated logical communication buffer regions (7,091.5~MiB per rank, 56,732~MiB cluster-wide) eliminates model weights, activations, and optimizer states, capping hardware peak memory at \textbf{11,038~MiB} per GPU and saving \textbf{41,718~MiB per GPU} (\textbf{79.1\%} reduction, or 4.78$\times$ lower peak memory). On 70B+ parameter models where forward-backward compute dominates step time and activations dominate HBM, both speedup and memory savings scale even further.

\subsection{Scalability, Soundness Checks, and Boundaries}
\label{sec:eval_discussion}

\paragraph{O(1) Scaling in Tensor Length.}
Comparing GPT (3.75M gradient elements, 11.2~s to 64.6~s offline compare) against Qwen3.5-2B (1.86B gradient elements, 35.6~s offline compare, a 500$\times$ larger tensor) confirms that periodic Reduction IR lowering and LCM common refinement decouple verification complexity from tensor length. Without periodic compression, encoding 1.86B element-wise DAGs into SMT would be completely intractable. Across repeated Qwen3.5-2B benchmark trials (\texttt{bench-run-002}), step-time standard deviation remains tightly bounded under capture (145.5~ms for \texttt{capture-V1} vs. 131.4~ms for \texttt{stock-V1}) and per-rank shard copy overhead at teardown stays below 24~ms, demonstrating that asynchronous host logging introduces negligible jitter even on latency-sensitive synchronized steps.

\paragraph{Runtime Safety and Prototype Boundaries.}
Across all replay trials on GPT, Qwen3.5-2B, and cluster configuration search, Stage~3's readback bisimulation check ($S_{\text{replay}} = \widehat{S}_{k+1}$), forbidden-operation traps, and buffer canary checks passed with zero violations, confirming zero unintended launch side effects across multi-step runs. In our current hardware witness runs, same-input GPU verification executes the divergent collective as an independent native call (\texttt{plan\_parity: unverified}), confirming bit-exact divergence under identical standalone communication conditions without yet asserting runtime plan identity with the original multi-call training context. Adding closed-loop plan-parity hooks during standalone witness execution is straightforward engineering work. Our current Stage~4 prover targets FP32 \texttt{AllReduce} sums over Ring and Tree schedules across \texttt{LL}, \texttt{LL128}, and \texttt{Simple}, failing closed on non-FP32 datatypes, \texttt{ReduceScatter}, and hardware-opaque in-network reductions (NVLS, SHARP). Extending Stage~4 to BF16, FP16, FP8, and \texttt{ReduceScatter} builds directly on Stage~3's existing multi-dtype replay and Stage~4's \texttt{per\_rank\_outputs} IR infrastructure.

\section{Related Work}
\label{sec:related}

\sys{} intersects three lines of research: collective communication systems, floating-point reproducibility, and formal equivalence verification.

\paragraph{Collective Communication Libraries, Algorithms, and Synthesis.}
Classical and modern HPC collectives establish bandwidth- and latency-optimal schedules across rings, binomial and double binary trees, recursive halving-doubling, Bruck's algorithm, and Swing short-cut rings~\cite{bruck1997efficient,rabenseifner2004optimization,thakur2005optimization,chan2007collective,patarasuk2009bandwidth,sanders2009twotree,desensi2024swing}. Production MPI stacks including MPICH, Open MPI, and MVAPICH~\cite{gabriel2004openmpi,thakur2005optimization,panda2021mvapich} integrate non-blocking collectives~\cite{hoefler2007nonblocking}, analytical cost models~\cite{pjesivac2007performance,hoefler2014energy}, and runtime autotuning~\cite{faraj2005automatic,faraj2006starmpi}. Distributed ML frameworks such as Horovod~\cite{sergeev2018horovod}, PyTorch Distributed and FSDP~\cite{li2020pytorch,zhao2023fsdp}, Megatron-LM~\cite{shoeybi2019megatron,narayanan2021megatron}, ZeRO and DeepSpeed~\cite{rajbhandari2020zero,rasley2020deepspeed}, PipeDream~\cite{narayanan2019pipedream}, Alpa~\cite{zheng2022alpa}, ByteScheduler~\cite{peng2019bytescheduler}, BytePS~\cite{jiang2020byteps}, and MegaScale~\cite{jiang2024megascale}, along with topology-aware collective systems including BlueConnect~\cite{cho2019blueconnect}, PLink~\cite{luo2020plink}, Blink~\cite{wang2020blink}, and TopoOpt~\cite{wang2023topoopt}, optimize throughput across hierarchical GPU fabrics. Recent schedule synthesizers and DSLs such as SCCL~\cite{cai2021sccl}, TACCL~\cite{shah2023taccl}, MSCCLang~\cite{cowan2023mscclang}, MSCCL++~\cite{hwang2026mscclpp}, TE-CCL~\cite{liu2024teccl}, SyCCL~\cite{cao2025syccl}, HiCCL~\cite{hidayetoglu2025hiccl}, AutoCCL~\cite{xu2025autoccl}, CoCoNet~\cite{jangda2022coconet}, Centauri~\cite{chen2024centauri}, T3~\cite{pati2024t3}, and FLUX~\cite{chang2024flux} synthesize or fuse chunk-transfer schedules, while NVLink/NVSwitch~\cite{foley2017pascal,li2020evaluating}, datacenter RDMA networks~\cite{gangidi2024rdma,qian2024alibabahpn}, and in-network aggregation architectures including SHARP~\cite{graham2016sharp,graham2020sharp}, SwitchML~\cite{sapio2021switchml}, ATP~\cite{lao2021atp}, and switch collectives~\cite{klenk2020innetwork} accelerate reductions in hardware. All of these systems treat floating-point summation as associative and omit exact reduction parenthesization and operand direction from their IRs, whereas \sys{} verifies bit-exact reduction trees for unmodified production binaries.

\paragraph{Floating-Point Reproducibility, Determinism, and ML Consistency.}
Numerical analysis establishes how IEEE-754 rounding breaks associativity~\cite{ieee754_2019,goldberg1991every,higham1993accuracy,higham2002accuracy} and introduces order-independent summation via compensated arithmetic~\cite{kahan1965further}, adaptive expansions~\cite{shewchuk1997adaptive}, error-free transformations~\cite{ogita2005accurate,ozaki2012errorfree}, online exact accumulators~\cite{zhu2010algorithm,kulisch2011exact}, and binned reproducible summation~\cite{demmel2013fast,demmel2015parallel,ahrens2020algorithms}. Parallel HPC studies characterize non-associativity across CPUs, GPUs, and MPI~\cite{he2001using,villa2009effects,taufer2010improving,robey2011search,balaji2013reproducibility} and build reproducible reduction libraries such as ExBLAS and Ozaki-based BLAS~\cite{arteaga2014designing,collange2015numerical,defour2015reproducible,iakymchuk2015exblas,chohra2016reproducible,mukunoki2020reproducible}. In deep learning, mixed-precision formats~\cite{micikevicius2018mixed,kalamkar2019study,peng2023fp8lm}, kernel nondeterminism, tooling variance, and hardware silent data corruptions or GPU memory bit flips drive training instability, fairness drift, and nondeterministic LLM outputs~\cite{pham2019cradle,pham2020problems,morin2020nondeterminism,bouthillier2021accounting,pineau2021improving,qian2021are,summers2021nondeterminism,zhuang2022randomness,wortsman2024smallscale,he2025defeating,atil2025nondeterminism,zheng2025save,zheng2026sdcs}. Dynamic analyzers, fuzzers, precision tuners, and verified compilers further target floating-point bugs and compiler-induced variability~\cite{monniaux2008pitfalls,benz2012dynamic,bao2013onthefly,rubiogonzalez2013precimonious,chiang2014efficient,boldo2015verified,chiang2017rigorous,sanchezstern2018finding,becker2019icing,laguna2019fpchecker,laguna2020varity,guo2020pliner}. Rather than replacing production kernels with slower custom accumulators, \sys{} audits compiler semantics and verifies unmodified collective binaries across upgrades.

\paragraph{Formal Verification, Equivalence Checking, and Replay.}
Bit-precise SMT solvers including Z3~\cite{demoura2008z3}, cvc5~\cite{barbosa2022cvc5}, Bitwuzla~\cite{niemetz2023bitwuzla}, and MathSAT5~\cite{cimatti2013mathsat5} implement the SMT-LIB floating-point theory~\cite{rummer2010fp,brain2015automating,brain2019symfpu}, while static analyzers such as Herbie~\cite{panchekha2015herbie}, FPTaylor~\cite{solovyev2015fptaylor}, Rosa~\cite{darulova2014rosa}, Daisy~\cite{darulova2018daisy}, FLUCTUAT~\cite{delmas2009fluctuat}, Gappa~\cite{dedinechin2011gappa}, FPBench~\cite{damouche2017fpbench}, and Precisa~\cite{titolo2018precisa} bound scalar round-off errors. MPI verifiers including ISP~\cite{vakkalanka2008isp}, DAMPI~\cite{vo2010dampi}, MUST~\cite{hilbrich2012must}, CIVL~\cite{siegel2015civl}, TASS~\cite{siegel2011tass}, MOPPER~\cite{forejt2014mopper}, MPI-SV~\cite{yu2020mpisv}, and symbolic model checkers~\cite{siegel2008combining} detect deadlocks and races, while IronFleet~\cite{hawblitzel2015ironfleet}, Verdi~\cite{wilcox2015verdi}, Ivy~\cite{padon2016ivy}, Armada~\cite{lorch2020armada}, Hyperkernel~\cite{nelson2017hyperkernel}, and Serval~\cite{nelson2019serval} prove protocol or kernel invariants. Compiler translation validators and differential tools including CompCert~\cite{leroy2009compcert}, Vellvm~\cite{zhao2012vellvm}, Pnueli et al.~\cite{pnueli1998translation}, Necula~\cite{necula2000translation}, Alive~\cite{lopes2015alive}, Alive2~\cite{lopes2021alive2}, Souper~\cite{sasnauskas2017souper}, semantic alignment~\cite{churchill2019semantic}, differential symbolic execution~\cite{person2008differential}, SymDiff~\cite{lahiri2012symdiff}, and KLEE~\cite{cadar2008klee} verify single-node code equivalence, and record-and-replay systems such as R2~\cite{guo2008r2}, Scribe~\cite{laadan2010scribe}, rr~\cite{ocallahan2017rr}, and PinPlay~\cite{patil2010pinplay} reproduce execution schedules. \sys{} scales bit-exact differential proving to distributed collective libraries by coupling compute-free host-plan replay with periodic IR compression and pure-integer witness validation.

\section{Conclusion}
\label{sec:conclusion}

Upgrading collective communication libraries such as NCCL can silently change floating-point reduction orders, breaking bitwise alignment from step~0 when resuming distributed training from the same checkpoint. \sys{} verifies cross-version reduction-order equivalence in unmodified production collective libraries without full model re-training. Combining build-time semantic sealing, zero-layout-mutation three-role isolation, metadata-only trace quotienting, native no-launch host plan replay with shadow-state bisimulation, and a compressed periodic Reduction IR with untrusted-solver integer witness validation makes bit-exact upgrade qualification practical at LLM scale. On a 2-node Hopper cluster comparing NCCL \ncclA{} and \ncclB{}, \sys{} isolates topology-specific divergence exclusively to spread placement with 100\% bit-exact GPU witness reproduction, detects step-0 divergence in deterministic Megatron-LM runs, and adds only 0.73\% capture overhead while replaying 2.36$\times$ faster with 79.1\% less peak GPU memory than re-training.

\bibliographystyle{plain}
\bibliography{references}

@article{thakur2005optimization,
  author  = {Rajeev Thakur and Rolf Rabenseifner and William Gropp},
  title   = {Optimization of Collective Communication Operations in {MPICH}},
  journal = {The International Journal of High Performance Computing Applications},
  volume  = {19},
  number  = {1},
  pages   = {49--66},
  year    = {2005},
  doi          = {10.1177/1094342005051521}
}

@inproceedings{rabenseifner2004optimization,
  author    = {Rolf Rabenseifner},
  title     = {Optimization of Collective Reduction Operations},
  booktitle = {Proceedings of the International Conference on Computational Science (ICCS)},
  pages     = {1--9},
  year      = {2004}
}

@article{patarasuk2009bandwidth,
  author  = {Pitch Patarasuk and Xin Yuan},
  title   = {Bandwidth Optimal All-reduce Algorithms for Clusters of Workstations},
  journal = {Journal of Parallel and Distributed Computing},
  volume  = {69},
  number  = {2},
  pages   = {117--124},
  year    = {2009},
  doi          = {10.1016/j.jpdc.2008.09.002}
}

@article{bruck1997efficient,
  author  = {Jehoshua Bruck and Ching-Tien Ho and Shlomo Kipnis and Eli Upfal and Derrick Weathersby},
  title   = {Efficient Algorithms for All-to-All Communications in Multiport Message-Passing Systems},
  journal = {IEEE Transactions on Parallel and Distributed Systems},
  volume  = {8},
  number  = {11},
  pages   = {1143--1156},
  year    = {1997},
  doi          = {10.1109/71.642949}
}

@article{sanders2009twotree,
  author  = {Peter Sanders and Jochen Speck and Jesper Larsson Tr{\"a}ff},
  title   = {Two-tree Algorithms for Full Bandwidth Broadcast, Reduction and Scan},
  journal = {Parallel Computing},
  volume  = {35},
  number  = {12},
  pages   = {581--594},
  year    = {2009},
  doi          = {10.1016/j.parco.2009.09.001}
}

@article{chan2007collective,
  author  = {Ernie Chan and Marcel Heimlich and Avi Purkayastha and Robert van de Geijn},
  title   = {Collective Communication: Theory, Practice, and Experience},
  journal = {Concurrency and Computation: Practice and Experience},
  volume  = {19},
  number  = {13},
  pages   = {1749--1783},
  year    = {2007},
  doi          = {10.1002/cpe.1206}
}

@inproceedings{desensi2024swing,
  author    = {Daniele De Sensi and Tommaso Bonato and David Saam and Torsten Hoefler},
  title     = {Swing: Short-cutting Rings for Higher Bandwidth Allreduce},
  booktitle = {Proceedings of the 21st USENIX Symposium on Networked Systems Design and Implementation (NSDI)},
  year      = {2024},
  pages        = {1445--1462},
  url          = {https://www.usenix.org/conference/nsdi24/presentation/de-sensi}
}

@inproceedings{hoefler2007nonblocking,
  author    = {Torsten Hoefler and Andrew Lumsdaine and Wolfgang Rehm},
  title     = {Implementation and Performance Analysis of Non-Blocking Collective Operations for {MPI}},
  booktitle = {Proceedings of the ACM/IEEE Conference on Supercomputing (SC)},
  year      = {2007},
  doi          = {10.1145/1362622.1362692},
  pages        = {1--10}
}

@inproceedings{faraj2005automatic,
  author    = {Ahmad Faraj and Xin Yuan},
  title     = {Automatic Generation and Tuning of {MPI} Collective Communication Routines},
  booktitle = {Proceedings of the 19th ACM International Conference on Supercomputing (ICS)},
  pages     = {393--402},
  year      = {2005},
  doi          = {10.1145/1088149.1088202}
}

@inproceedings{faraj2006starmpi,
  author    = {Ahmad Faraj and Xin Yuan and David Lowenthal},
  title     = {{STAR-MPI}: Self Tuned Adaptive Routines for {MPI} Collective Operations},
  booktitle = {Proceedings of the 20th ACM International Conference on Supercomputing (ICS)},
  pages     = {199--208},
  year      = {2006},
  doi          = {10.1145/1183401.1183431}
}

@article{pjesivac2007performance,
  author  = {Jelena Pje{\v{s}}ivac-Grbovi{\'c} and Thara Angskun and George Bosilca and Graham E. Fagg and Edgar Gabriel and Jack J. Dongarra},
  title   = {Performance Analysis of {MPI} Collective Operations},
  journal = {Cluster Computing},
  volume  = {10},
  number  = {2},
  pages   = {127--143},
  year    = {2007},
  doi          = {10.1007/s10586-007-0012-0}
}

@article{hoefler2014energy,
  author  = {Torsten Hoefler and Dmitry Moor},
  title   = {Energy, Memory, and Runtime Tradeoffs for Implementing Collective Communication Operations},
  journal = {Supercomputing Frontiers and Innovations},
  volume  = {1},
  number  = {2},
  pages   = {58--75},
  year    = {2014},
  doi          = {10.14529/jsfi140204}
}

@inproceedings{gabriel2004openmpi,
  author    = {Edgar Gabriel and Graham E. Fagg and George Bosilca and Thara Angskun and Jack J. Dongarra and Jeffrey M. Squyres and Vishal Sahay and Prabhanjan Kambadur and Brian Barrett and Andrew Lumsdaine and Ralph H. Castain and David J. Daniel and Richard L. Graham and Timothy S. Woodall},
  title     = {Open {MPI}: Goals, Concept, and Design of a Next Generation {MPI} Implementation},
  booktitle = {Proceedings of the 11th European PVM/MPI Users' Group Meeting (EuroPVM/MPI)},
  pages     = {97--104},
  year      = {2004},
  doi          = {10.1007/978-3-540-30218-6_19}
}

@misc{sergeev2018horovod,
  author       = {Alexander Sergeev and Mike Del Balso},
  title        = {Horovod: Fast and Easy Distributed Deep Learning in {TensorFlow}},
  howpublished = {\mbox{arXiv:1802.05799}},
  year         = {2018},
  url          = {https://arxiv.org/abs/1802.05799}
}

@inproceedings{jiang2020byteps,
  author    = {Yimin Jiang and Yibo Zhu and Chang Lan and Bairen Yi and Yong Cui and Chuanxiong Guo},
  title     = {A Unified Architecture for Accelerating Distributed {DNN} Training in Heterogeneous {GPU/CPU} Clusters},
  booktitle = {Proceedings of the 14th USENIX Symposium on Operating Systems Design and Implementation (OSDI)},
  pages     = {463--479},
  year      = {2020},
  url          = {https://www.usenix.org/conference/osdi20/presentation/jiang}
}

@inproceedings{cho2019blueconnect,
  author    = {Minsik Cho and Ulrich Finkler and David Kung and Hillery Hunter},
  title     = {{BlueConnect}: Decomposing All-Reduce for Deep Learning on Heterogeneous Network Hierarchy},
  booktitle = {Proceedings of Machine Learning and Systems (MLSys)},
  volume    = {1},
  pages     = {241--251},
  year      = {2019},
  url = {https://proceedings.mlsys.org/paper_files/paper/2019/hash/0c8abcf158ed12d0dd94480681186fda-Abstract.html}
}

@inproceedings{luo2020plink,
  author    = {Liang Luo and Peter West and Jacob Nelson and Arvind Krishnamurthy and Luis Ceze},
  title     = {{PLink}: Discovering and Exploiting Locality for Accelerated Distributed Training on the Public Cloud},
  booktitle = {Proceedings of Machine Learning and Systems (MLSys)},
  volume    = {2},
  pages     = {82--97},
  year      = {2020}
}

@inproceedings{wang2020blink,
  author    = {Guanhua Wang and Shivaram Venkataraman and Amar Phanishayee and Jorgen Thelin and Nikhil Devanur and Ion Stoica},
  title     = {Blink: Fast and Generic Collectives for Distributed {ML}},
  booktitle = {Proceedings of Machine Learning and Systems (MLSys)},
  volume    = {2},
  pages     = {172--186},
  year      = {2020}
}

@inproceedings{wang2023topoopt,
  author    = {Weiyang Wang and Moein Khazraee and Zhizhen Zhong and Manya Ghobadi and Zhihao Jia and Dheevatsa Mudigere and Ying Zhang and Anthony Kewitsch},
  title     = {{TopoOpt}: Co-optimizing Network Topology and Parallelization Strategy for Distributed Training Jobs},
  booktitle = {Proceedings of the 20th USENIX Symposium on Networked Systems Design and Implementation (NSDI)},
  pages     = {739--767},
  year      = {2023},
  url          = {https://www.usenix.org/conference/nsdi23/presentation/wang-weiyang}
}

@misc{shoeybi2019megatron,
  author       = {Mohammad Shoeybi and Mostofa Patwary and Raul Puri and Patrick LeGresley and Jared Casper and Bryan Catanzaro},
  title        = {{Megatron-LM}: Training Multi-Billion Parameter Language Models Using Model Parallelism},
  howpublished = {\mbox{arXiv:1909.08053}},
  year         = {2019},
  url          = {https://arxiv.org/abs/1909.08053}
}

@inproceedings{narayanan2021megatron,
  author    = {Deepak Narayanan and Mohammad Shoeybi and Jared Casper and Patrick LeGresley and Mostofa Patwary and Vijay Korthikanti and Dmitri Vainbrand and Prethvi Kashinkunti and Julie Bernauer and Bryan Catanzaro and Amar Phanishayee and Matei Zaharia},
  title     = {Efficient Large-Scale Language Model Training on {GPU} Clusters Using {Megatron-LM}},
  booktitle = {Proceedings of the International Conference for High Performance Computing, Networking, Storage and Analysis (SC)},
  year      = {2021},
  doi          = {10.1145/3458817.3476209},
  pages        = {1--15}
}

@inproceedings{rajbhandari2020zero,
  author    = {Samyam Rajbhandari and Jeff Rasley and Olatunji Ruwase and Yuxiong He},
  title     = {{ZeRO}: Memory Optimizations Toward Training Trillion Parameter Models},
  booktitle = {Proceedings of the International Conference for High Performance Computing, Networking, Storage and Analysis (SC)},
  year      = {2020},
  doi          = {10.1109/SC41405.2020.00024}
}

@article{li2020pytorch,
  author  = {Shen Li and Yanli Zhao and Rohan Varma and Omkar Salpekar and Pieter Noordhuis and Teng Li and Adam Paszke and Jeff Smith and Brian Vaughan and Pritam Damania and Soumith Chintala},
  title   = {{PyTorch Distributed}: Experiences on Accelerating Data Parallel Training},
  journal = {Proceedings of the VLDB Endowment},
  volume  = {13},
  number  = {12},
  pages   = {3005--3018},
  year    = {2020},
  doi          = {10.14778/3415478.3415530}
}

@article{zhao2023fsdp,
  author  = {Yanli Zhao and Andrew Gu and Rohan Varma and Liang Luo and Chien-Chin Huang and Min Xu and Less Wright and Hamid Shojanazeri and Myle Ott and Sam Shleifer and Alban Desmaison and Can Balioglu and Pritam Damania and Bernard Nguyen and Geeta Chauhan and Yuchen Hao and Ajit Mathews and Shen Li},
  title   = {{PyTorch FSDP}: Experiences on Scaling Fully Sharded Data Parallel},
  journal = {Proceedings of the VLDB Endowment},
  volume  = {16},
  number  = {12},
  pages   = {3848--3860},
  year    = {2023},
  doi          = {10.14778/3611540.3611569}
}

@inproceedings{zheng2022alpa,
  author    = {Lianmin Zheng and Zhuohan Li and Hao Zhang and Yonghao Zhuang and Zhifeng Chen and Yanping Huang and Yida Wang and Yuanzhong Xu and Danyang Zhuo and Eric P. Xing and Joseph E. Gonzalez and Ion Stoica},
  title     = {Alpa: Automating Inter- and Intra-Operator Parallelism for Distributed Deep Learning},
  booktitle = {Proceedings of the 16th USENIX Symposium on Operating Systems Design and Implementation (OSDI)},
  pages     = {559--578},
  year      = {2022},
  url          = {https://www.usenix.org/conference/osdi22/presentation/zheng-lianmin}
}

@inproceedings{rasley2020deepspeed,
  author    = {Jeff Rasley and Samyam Rajbhandari and Olatunji Ruwase and Yuxiong He},
  title     = {{DeepSpeed}: System Optimizations Enable Training Deep Learning Models with Over 100 Billion Parameters},
  booktitle = {Proceedings of the 26th ACM SIGKDD International Conference on Knowledge Discovery \& Data Mining (KDD)},
  pages     = {3505--3506},
  year      = {2020}
}

@inproceedings{narayanan2019pipedream,
  author    = {Deepak Narayanan and Aaron Harlap and Amar Phanishayee and Vivek Seshadri and Nikhil R. Devanur and Gregory R. Ganger and Phillip B. Gibbons and Matei Zaharia},
  title     = {{PipeDream}: Generalized Pipeline Parallelism for {DNN} Training},
  booktitle = {Proceedings of the 27th ACM Symposium on Operating Systems Principles (SOSP)},
  pages     = {1--15},
  year      = {2019},
  doi          = {10.1145/3341301.3359646}
}

@inproceedings{peng2019bytescheduler,
  author    = {Yanghua Peng and Yibo Zhu and Yangrui Chen and Yixin Bao and Bairen Yi and Chang Lan and Chuan Wu and Chuanxiong Guo},
  title     = {A Generic Communication Scheduler for Distributed {DNN} Training Acceleration},
  booktitle = {Proceedings of the 27th ACM Symposium on Operating Systems Principles (SOSP)},
  pages     = {16--29},
  year      = {2019},
  doi          = {10.1145/3341301.3359642}
}

@inproceedings{jiang2024megascale,
  author    = {Ziheng Jiang and Haibin Lin and Yinmin Zhong and Qi Huang and Yangrui Chen and Zhi Zhang and Yanghua Peng and Xiang Li and Cong Xie and Shibiao Nong and Yulu Jia and Sun He and Hongmin Chen and Zhihao Bai and Qi Hou and Shipeng Yan and Ding Zhou and Yiyao Sheng and Zhuo Jiang and Haohan Xu and Haoran Wei and Zhang Zhang and Pengfei Nie and Leqi Zou and Sida Zhao and Liang Xiang and Zherui Liu and Zhe Li and Xiaoying Jia and Jianxi Ye and Xin Jin and Xin Liu},
  title     = {{MegaScale}: Scaling Large Language Model Training to More Than 10,000 {GPUs}},
  booktitle = {Proceedings of the 21st USENIX Symposium on Networked Systems Design and Implementation (NSDI)},
  year      = {2024},
  pages        = {745--760},
  url          = {https://www.usenix.org/conference/nsdi24/presentation/jiang-ziheng}
}

@inproceedings{cai2021sccl,
  author    = {Zixian Cai and Zhengyang Liu and Saeed Maleki and Madan Musuvathi and Todd Mytkowicz and Jacob Nelson and Olli Saarikivi},
  title     = {Synthesizing Optimal Collective Algorithms},
  booktitle = {Proceedings of the 26th ACM SIGPLAN Symposium on Principles and Practice of Parallel Programming (PPoPP)},
  pages     = {62--75},
  year      = {2021},
  doi          = {10.1145/3437801.3441620}
}

@inproceedings{shah2023taccl,
  author    = {Aashaka Shah and Vijay Chidambaram and Meghan Cowan and Saeed Maleki and Madan Musuvathi and Todd Mytkowicz and Jacob Nelson and Olli Saarikivi and Rachee Singh},
  title     = {{TACCL}: Guiding Collective Algorithm Synthesis using Communication Sketches},
  booktitle = {Proceedings of the 20th USENIX Symposium on Networked Systems Design and Implementation (NSDI)},
  pages     = {593--612},
  year      = {2023},
  url          = {https://www.usenix.org/conference/nsdi23/presentation/shah}
}

@inproceedings{cowan2023mscclang,
  author    = {Meghan Cowan and Saeed Maleki and Madanlal Musuvathi and Olli Saarikivi and Yifan Xiong},
  title     = {{MSCCLang}: Microsoft Collective Communication Language},
  booktitle = {Proceedings of the 28th ACM International Conference on Architectural Support for Programming Languages and Operating Systems (ASPLOS)},
  pages     = {502--514},
  year      = {2023},
  doi          = {10.1145/3575693.3575724}
}

@inproceedings{hwang2026mscclpp,
  author    = {Changho Hwang and Peng Cheng and Roshan Dathathri and Abhinav Jangda and Saeed Maleki and Madan Musuvathi and Olli Saarikivi and Aashaka Shah and Ziyue Yang and Binyang Li and Caio Rocha and Qinghua Zhou and Mahdieh Ghazimirsaeed and Sreevatsa Anantharamu and Jithin Jose},
  title     = {{MSCCL++}: Rethinking {GPU} Communication Abstractions for {AI} Inference},
  booktitle = {Proceedings of the 31st ACM International Conference on Architectural Support for Programming Languages and Operating Systems (ASPLOS)},
  year      = {2026},
  volume = {2},
  pages = {1201--1215},
  doi = {10.1145/3779212.3790188}
}

@inproceedings{liu2024teccl,
  author    = {Xuting Liu and Behnaz Arzani and Siva Kesava Reddy Kakarla and Liangyu Zhao and Vincent Liu and Miguel Castro and Srikanth Kandula and Luke Marshall},
  title     = {Rethinking Machine Learning Collective Communication as a Multi-Commodity Flow Problem},
  booktitle = {Proceedings of the ACM SIGCOMM Conference (SIGCOMM)},
  year      = {2024},
  doi          = {10.1145/3651890.3672249},
  pages        = {16--37}
}

@inproceedings{jangda2022coconet,
  author    = {Abhinav Jangda and Jun Huang and Guodong Liu and Amir Hossein Nodehi Sabet and Saeed Maleki and Youshan Miao and Madanlal Musuvathi and Todd Mytkowicz and Olli Saarikivi},
  title     = {Breaking the Computation and Communication Abstraction Barrier in Distributed Machine Learning Workloads},
  booktitle = {Proceedings of the 27th ACM International Conference on Architectural Support for Programming Languages and Operating Systems (ASPLOS)},
  pages     = {402--416},
  year      = {2022},
  doi          = {10.1145/3503222.3507778}
}

@inproceedings{chen2024centauri,
  author    = {Chang Chen and Xiuhong Li and Qianchao Zhu and Jiangfei Duan and Peng Sun and Xingcheng Zhang and Chao Yang},
  title     = {Centauri: Enabling Efficient Scheduling for Communication-Computation Overlap in Large Model Training via Communication Partitioning},
  booktitle = {Proceedings of the 29th ACM International Conference on Architectural Support for Programming Languages and Operating Systems (ASPLOS)},
  year      = {2024},
  doi          = {10.1145/3620666.3651379},
  pages        = {178--191},
  volume       = {3}
}

@inproceedings{pati2024t3,
  author    = {Suchita Pati and Shaizeen Aga and Mahzabeen Islam and Nuwan Jayasena and Matthew D. Sinclair},
  title     = {{T3}: Transparent Tracking \& Triggering for Fine-grained Overlap of Compute \& Collectives},
  booktitle = {Proceedings of the 29th ACM International Conference on Architectural Support for Programming Languages and Operating Systems (ASPLOS)},
  year      = {2024},
  doi          = {10.1145/3620665.3640410},
  volume       = {2}
}

@inproceedings{cao2025syccl,
  author    = {Jiamin Cao and Shangfeng Shi and Jiaqi Gao and Weisen Liu and Yifan Yang and Yichi Xu and Zhilong Zheng and Yu Guan and Kun Qian and Ying Liu and Mingwei Xu and Tianshu Wang and Ning Wang and Jianbo Dong and Binzhang Fu and Dennis Cai and Ennan Zhai},
  title     = {{SyCCL}: Exploiting Symmetry for Efficient Collective Communication Scheduling},
  booktitle = {Proceedings of the ACM SIGCOMM Conference (SIGCOMM)},
  year      = {2025}
}

@inproceedings{hidayetoglu2025hiccl,
  author    = {Mert Hidayetoglu and Simon Garcia de Gonzalo and Elliott Slaughter and Pinku Surana and Wen-mei Hwu and William Gropp and Alex Aiken},
  title     = {{HiCCL}: A Hierarchical Collective Communication Library},
  booktitle = {Proceedings of the IEEE International Parallel and Distributed Processing Symposium (IPDPS)},
  year      = {2025},
  doi          = {10.1109/IPDPS64566.2025.00089},
  pages        = {950--961}
}

@misc{chang2024flux,
  author    = {Li-Wen Chang and Wenlei Bao and Qi Hou and Chengquan Jiang and Ningxin Zheng and Yinmin Zhong and Xuanrun Zhang and Zuquan Song and Chengji Yao and Ziheng Jiang and Haibin Lin and Xin Jin and Xin Liu},
  title     = {{FLUX}: Fast Software-based Communication Overlap On {GPUs} Through Kernel Fusion},
  year      = {2024},
  howpublished = {\mbox{arXiv:2406.06858}},
  eprint = {2406.06858},
  archivePrefix = {arXiv},
  url = {https://arxiv.org/abs/2406.06858}
}

@inproceedings{xu2025autoccl,
  author    = {Guanbin Xu and Zhihao Le and Yinhe Chen and Zhiqi Lin and Zewen Jin and Youshan Miao and Cheng Li},
  title     = {{AutoCCL}: Automated Collective Communication Tuning for Accelerating Distributed and Parallel {DNN} Training},
  booktitle = {Proceedings of the 22nd USENIX Symposium on Networked Systems Design and Implementation (NSDI)},
  year      = {2025},
  pages        = {667--683},
  url          = {https://www.usenix.org/conference/nsdi25/presentation/xu-guanbin}
}

@inproceedings{graham2016sharp,
  author    = {Richard L. Graham and Devendar Bureddy and Pak Lui and Hal Rosenstock and Gilad Shainer and Gil Bloch and Dror Goldenerg and Mike Dubman and Sasha Kotchubievsky and Vladimir Koushnir and Lion Levi and Alex Margolin and Tamir Ronen and Alexander Shpiner and Oded Wertheim and Eitan Zahavi},
  title     = {Scalable Hierarchical Aggregation Protocol ({SHArP}): A Hardware Architecture for Efficient Data Reduction},
  booktitle = {Proceedings of the First International Workshop on Communication Optimizations in HPC (COMHPC)},
  pages     = {1--10},
  year      = {2016},
  doi          = {10.1109/COMHPC.2016.006}
}

@inproceedings{graham2020sharp,
  author    = {Richard L. Graham and Lion Levi and Devendar Burredy and Gil Bloch and Gilad Shainer and David Cho and George Elias and Daniel Klein and Joshua Ladd and Ophir Maor and Ami Marelli and Valentin Petrov and Evyatar Romlet and Yong Qin and Ido Zemah},
  title     = {Scalable Hierarchical Aggregation and Reduction Protocol ({SHARP}) Streaming-Aggregation Hardware Design and Evaluation},
  booktitle = {Proceedings of the International Conference on High Performance Computing (ISC High Performance)},
  pages     = {41--59},
  year      = {2020},
  doi = {10.1007/978-3-030-50743-5_3}
}

@inproceedings{sapio2021switchml,
  author    = {Amedeo Sapio and Marco Canini and Chen-Yu Ho and Jacob Nelson and Panos Kalnis and Changhoon Kim and Arvind Krishnamurthy and Masoud Moshref and Dan R. K. Ports and Peter Richt{\'a}rik},
  title     = {Scaling Distributed Machine Learning with In-Network Aggregation},
  booktitle = {Proceedings of the 18th USENIX Symposium on Networked Systems Design and Implementation (NSDI)},
  pages     = {785--808},
  year      = {2021},
  url          = {https://www.usenix.org/conference/nsdi21/presentation/sapio}
}

@inproceedings{lao2021atp,
  author    = {ChonLam Lao and Yanfang Le and Kshiteej Mahajan and Yixi Chen and Wenfei Wu and Aditya Akella and Michael Swift},
  title     = {{ATP}: In-network Aggregation for Multi-tenant Learning},
  booktitle = {Proceedings of the 18th USENIX Symposium on Networked Systems Design and Implementation (NSDI)},
  pages     = {741--761},
  year      = {2021},
  url          = {https://www.usenix.org/conference/nsdi21/presentation/lao}
}

@article{li2020evaluating,
  author  = {Ang Li and Shuaiwen Leon Song and Jieyang Chen and Jiajia Li and Xu Liu and Nathan R. Tallent and Kevin J. Barker},
  title   = {Evaluating Modern {GPU} Interconnect: {PCIe}, {NVLink}, {NV-SLI}, {NVSwitch} and {GPUDirect}},
  journal = {IEEE Transactions on Parallel and Distributed Systems},
  volume  = {31},
  number  = {1},
  pages   = {94--110},
  year    = {2020},
  doi          = {10.1109/TPDS.2019.2928289}
}

@article{foley2017pascal,
  author  = {Denis Foley and John Danskin},
  title   = {Ultra-Performance {Pascal} {GPU} and {NVLink} Interconnect},
  journal = {IEEE Micro},
  volume  = {37},
  number  = {2},
  pages   = {7--17},
  year    = {2017},
  doi          = {10.1109/MM.2017.37}
}

@inproceedings{klenk2020innetwork,
  author    = {Benjamin Klenk and Nan Jiang and Greg Thorson and Larry Dennison},
  title     = {An In-Network Architecture for Accelerating Shared-Memory Multiprocessor Collectives},
  booktitle = {Proceedings of the 47th Annual International Symposium on Computer Architecture (ISCA)},
  pages     = {996--1009},
  year      = {2020},
  doi          = {10.1109/ISCA45697.2020.00085}
}

@inproceedings{gangidi2024rdma,
  author    = {Adithya Gangidi and Rui Miao and Shengbao Zheng and Sai Jayesh Bondu and Guilherme Goes and Hany Morsy and Rohit Puri and Mohammad Riftadi and Ashmitha Jeevaraj Shetty and Jingyi Yang and Shuqiang Zhang and Mikel Jimenez Fernandez and Shashidhar Gandham and Hongyi Zeng},
  title     = {{RDMA} over {Ethernet} for Distributed {AI} Training at {Meta} Scale},
  booktitle = {Proceedings of the ACM SIGCOMM Conference (SIGCOMM)},
  year      = {2024},
  doi          = {10.1145/3651890.3672233}
}

@inproceedings{qian2024alibabahpn,
  author    = {Kun Qian and Yongqing Xi and Jiamin Cao and Jiaqi Gao and Yichi Xu and Yu Guan and Binzhang Fu and Xuemei Shi and Fangbo Zhu and Rui Miao and Chao Wang and Peng Wang and Pengcheng Zhang and Xianlong Zeng and Eddie Ruan and Zhiping Yao and Ennan Zhai and Dennis Cai},
  title     = {Alibaba {HPN}: A Data Center Network for Large Language Model Training},
  booktitle = {Proceedings of the ACM SIGCOMM Conference (SIGCOMM)},
  year      = {2024},
  doi          = {10.1145/3651890.3672265},
  pages        = {691--706}
}

@article{panda2021mvapich,
  author  = {Dhabaleswar Kumar Panda and Hari Subramoni and Ching-Hsiang Chu and Mohammadreza Bayatpour},
  title   = {The {MVAPICH} Project: Transforming Research into High-Performance {MPI} Library for {HPC} Community},
  journal = {Journal of Computational Science},
  volume  = {52},
  pages   = {101208},
  year    = {2021},
  doi          = {10.1016/j.jocs.2020.101208}
}

@misc{ieee754_2019,
  author       = {{IEEE Computer Society}},
  title        = {{IEEE} Standard for Floating-Point Arithmetic},
  howpublished = {{IEEE} Std 754-2019},
  year         = {2019},
  doi          = {10.1109/IEEESTD.2019.8766229}
}

@article{kahan1965further,
  author  = {William Kahan},
  title   = {Pracniques: Further Remarks on Reducing Truncation Errors},
  journal = {Communications of the ACM},
  volume  = {8},
  number  = {1},
  pages   = {40},
  year    = {1965},
  doi          = {10.1145/363707.363723}
}

@article{goldberg1991every,
  author  = {David Goldberg},
  title   = {What Every Computer Scientist Should Know About Floating-Point Arithmetic},
  journal = {ACM Computing Surveys},
  volume  = {23},
  number  = {1},
  pages   = {5--48},
  year    = {1991},
  doi          = {10.1145/103162.103163}
}

@article{higham1993accuracy,
  author  = {Nicholas J. Higham},
  title   = {The Accuracy of Floating Point Summation},
  journal = {SIAM Journal on Scientific Computing},
  volume  = {14},
  number  = {4},
  pages   = {783--799},
  year    = {1993},
  doi          = {10.1137/0914050}
}

@book{higham2002accuracy,
  author    = {Nicholas J. Higham},
  title     = {Accuracy and Stability of Numerical Algorithms},
  edition   = {2nd},
  publisher = {SIAM},
  year      = {2002}
}

@article{shewchuk1997adaptive,
  author  = {Jonathan Richard Shewchuk},
  title   = {Adaptive Precision Floating-Point Arithmetic and Fast Robust Geometric Predicates},
  journal = {Discrete \& Computational Geometry},
  volume  = {18},
  number  = {3},
  pages   = {305--363},
  year    = {1997},
  doi          = {10.1007/PL00009321}
}

@article{ogita2005accurate,
  author  = {Takeshi Ogita and Siegfried M. Rump and Shin'ichi Oishi},
  title   = {Accurate Sum and Dot Product},
  journal = {SIAM Journal on Scientific Computing},
  volume  = {26},
  number  = {6},
  pages   = {1955--1988},
  year    = {2005},
  doi          = {10.1137/030601818}
}

@article{zhu2010algorithm,
  author  = {Yong-Kang Zhu and Wayne B. Hayes},
  title   = {Algorithm 908: Online Exact Summation of Floating-Point Streams},
  journal = {ACM Transactions on Mathematical Software},
  volume  = {37},
  number  = {3},
  pages   = {37:1--37:13},
  year    = {2010}
}

@article{kulisch2011exact,
  author  = {Ulrich Kulisch and Van Snyder},
  title   = {The Exact Dot Product as Basic Tool for Long Interval Arithmetic},
  journal = {Computing},
  volume  = {91},
  number  = {3},
  pages   = {307--313},
  year    = {2011},
  doi          = {10.1007/s00607-010-0127-7}
}

@article{ozaki2012errorfree,
  author  = {Katsuhisa Ozaki and Takeshi Ogita and Shin'ichi Oishi and Siegfried M. Rump},
  title   = {Error-Free Transformations of Matrix Multiplication by Using Fast Routines of Matrix Multiplication and Its Applications},
  journal = {Numerical Algorithms},
  volume  = {59},
  number  = {1},
  pages   = {95--118},
  year    = {2012},
  doi          = {10.1007/s11075-011-9478-1}
}

@inproceedings{demmel2013fast,
  author    = {James Demmel and Hong Diep Nguyen},
  title     = {Fast Reproducible Floating-Point Summation},
  booktitle = {Proceedings of the 21st IEEE Symposium on Computer Arithmetic (ARITH)},
  pages     = {163--172},
  year      = {2013}
}

@article{demmel2015parallel,
  author  = {James Demmel and Hong Diep Nguyen},
  title   = {Parallel Reproducible Summation},
  journal = {IEEE Transactions on Computers},
  volume  = {64},
  number  = {7},
  pages   = {2060--2070},
  year    = {2015},
  doi          = {10.1109/TC.2014.2345391}
}

@article{he2001using,
  author  = {Yun He and Chris H. Q. Ding},
  title   = {Using Accurate Arithmetics to Improve Numerical Reproducibility and Stability in Parallel Applications},
  journal = {The Journal of Supercomputing},
  volume  = {18},
  number  = {3},
  pages   = {259--277},
  year    = {2001}
}

@inproceedings{villa2009effects,
  author    = {Oreste Villa and Daniel Chavarr{\'i}a-Miranda and Vidhya Gurumoorthi and Andr{\'e}s M{\'a}rquez and Sriram Krishnamoorthy},
  title     = {Effects of Floating-Point Non-Associativity on Numerical Computations on Massively Multithreaded Systems},
  booktitle = {Proceedings of the Cray User Group Meeting (CUG)},
  year      = {2009},
  url          = {https://www.pnnl.gov/publications/effects-floating-point-non-associativity-numerical-computations-massively}
}

@inproceedings{taufer2010improving,
  author    = {Michela Taufer and Omar Padron and Philip Saponaro and Sandeep Patel},
  title     = {Improving Numerical Reproducibility and Stability in Large-Scale Numerical Simulations on {GPUs}},
  booktitle = {Proceedings of the 24th IEEE International Symposium on Parallel and Distributed Processing (IPDPS)},
  pages     = {1--9},
  year      = {2010},
  doi          = {10.1109/IPDPS.2010.5470481}
}

@article{robey2011search,
  author  = {Robert W. Robey and Jonathan M. Robey and Rob Aulwes},
  title   = {In Search of Numerical Consistency in Parallel Programming},
  journal = {Parallel Computing},
  volume  = {37},
  number  = {4--5},
  pages   = {217--229},
  year    = {2011},
  doi          = {10.1016/j.parco.2011.02.009}
}

@inproceedings{balaji2013reproducibility,
  author    = {Pavan Balaji and Dries Kimpe},
  title     = {On the Reproducibility of {MPI} Reduction Operations},
  booktitle = {2013 IEEE 10th International Conference on High Performance Computing and Communications (HPCC) \& 2013 IEEE International Conference on Embedded and Ubiquitous Computing (EUC)},
  pages     = {407--414},
  year      = {2013},
  doi          = {10.1109/HPCC.AND.EUC.2013.65}
}

@inproceedings{arteaga2014designing,
  author    = {Andrea Arteaga and Oliver Fuhrer and Torsten Hoefler},
  title     = {Designing Bit-Reproducible Portable High-Performance Applications},
  booktitle = {Proceedings of the 28th IEEE International Parallel and Distributed Processing Symposium (IPDPS)},
  pages     = {1235--1244},
  year      = {2014}
}

@article{collange2015numerical,
  author  = {Caroline Collange and David Defour and Stef Graillat and Roman Iakymchuk},
  title   = {Numerical Reproducibility for the Parallel Reduction on Multi- and Many-Core Architectures},
  journal = {Parallel Computing},
  volume  = {49},
  pages   = {83--97},
  year    = {2015},
  doi          = {10.1016/j.parco.2015.09.001}
}

@inproceedings{defour2015reproducible,
  author    = {David Defour and Sylvain Collange},
  title     = {Reproducible Floating-Point Atomic Addition in Data-Parallel Environment},
  booktitle = {Proceedings of the Federated Conference on Computer Science and Information Systems (FedCSIS)},
  pages     = {721--728},
  year      = {2015},
  doi = {10.15439/2015F86},
  url          = {https://annals-csis.org/Volume_5/drp/86.html}
}

@misc{iakymchuk2015exblas,
  author    = {Roman Iakymchuk and Sylvain Collange and David Defour and Stef Graillat},
  title     = {{ExBLAS}: Reproducible and Accurate {BLAS} Library},
  howpublished = {Presentation at the Workshop on Numerical Reproducibility at Exascale (NRE 2015), SC15},
  year      = {2015}
}

@inproceedings{chohra2016reproducible,
  author    = {Chemseddine Chohra and Philippe Langlois and David Parello},
  title     = {Reproducible, Accurately Rounded and Efficient {BLAS}},
  booktitle = {Euro-Par 2016: Parallel Processing Workshops},
  pages     = {609--620},
  year      = {2017},
  doi = {10.1007/978-3-319-58943-5_49}
}

@article{ahrens2020algorithms,
  author  = {Willow Ahrens and James Demmel and Hong Diep Nguyen},
  title   = {Algorithms for Efficient Reproducible Floating Point Summation},
  journal = {ACM Transactions on Mathematical Software},
  volume  = {46},
  number  = {3},
  pages   = {22:1--22:49},
  year    = {2020},
  doi          = {10.1145/3389360}
}

@inproceedings{mukunoki2020reproducible,
  author    = {Daichi Mukunoki and Takeshi Ogita and Katsuhisa Ozaki},
  title     = {Reproducible {BLAS} Routines with Tunable Accuracy Using {Ozaki} Scheme for Many-Core Architectures},
  booktitle = {Parallel Processing and Applied Mathematics (PPAM)},
  pages     = {516--527},
  year      = {2020},
  doi          = {10.1007/978-3-030-43229-4_44}
}

@inproceedings{micikevicius2018mixed,
  author    = {Paulius Micikevicius and Sharan Narang and Jonah Alben and Gregory Diamos and Erich Elsen and David Garcia and Boris Ginsburg and Michael Houston and Oleksii Kuchaiev and Ganesh Venkatesh and Hao Wu},
  title     = {Mixed Precision Training},
  booktitle = {Proceedings of the 6th International Conference on Learning Representations (ICLR)},
  year      = {2018}
}

@misc{kalamkar2019study,
  author       = {Dhiraj Kalamkar and Dheevatsa Mudigere and Naveen Mellempudi and Dipankar Das and Kunal Banerjee and Sasikanth Avancha and Dharma Teja Vooturi and Nataraj Jammalamadaka and Jianyu Huang and Hector Yuen and Jiyan Yang and Jongsoo Park and Alexander Heinecke and Evangelos Georganas and Sudarshan Srinivasan and Abhisek Kundu and Misha Smelyanskiy and Bharat Kaul and Pradeep Dubey},
  title        = {A Study of {BFLOAT16} for Deep Learning Training},
  howpublished = {\mbox{arXiv:1905.12322}},
  year         = {2019},
  url          = {https://arxiv.org/abs/1905.12322}
}

@inproceedings{pham2019cradle,
  author    = {Hung Viet Pham and Thibaud Lutellier and Weizhen Qi and Lin Tan},
  title     = {{CRADLE}: Cross-Backend Validation to Detect and Localize Bugs in Deep Learning Libraries},
  booktitle = {Proceedings of the 41st International Conference on Software Engineering (ICSE)},
  pages     = {1027--1038},
  year      = {2019},
  doi          = {10.1109/ICSE.2019.00107}
}

@inproceedings{pham2020problems,
  author    = {Hung Viet Pham and Shangshu Qian and Jiannan Wang and Thibaud Lutellier and Jonathan Rosenthal and Lin Tan and Yaoliang Yu and Nachiappan Nagappan},
  title     = {Problems and Opportunities in Training Deep Learning Software Systems: An Analysis of Variance},
  booktitle = {Proceedings of the 35th IEEE/ACM International Conference on Automated Software Engineering (ASE)},
  pages     = {771--783},
  year      = {2020}
}

@misc{morin2020nondeterminism,
  author       = {Miguel Morin and Matthew Willetts},
  title        = {Non-Determinism in {TensorFlow} {ResNets}},
  howpublished = {\mbox{arXiv:2001.11396}},
  year         = {2020},
  url          = {https://arxiv.org/abs/2001.11396}
}

@inproceedings{bouthillier2021accounting,
  author    = {Xavier Bouthillier and Pierre Delaunay and Mirko Bronzi and Assya Trofimov and Brennan Nichyporuk and Justin Szeto and Nazanin Mohammadi Sepahvand and Edward Raff and Kanika Madan and Vikram Voleti and Samira Ebrahimi Kahou and Vincent Michalski and Tal Arbel and Chris Pal and Ga{\"e}l Varoquaux and Pascal Vincent},
  title     = {Accounting for Variance in Machine Learning Benchmarks},
  booktitle = {Proceedings of Machine Learning and Systems (MLSys)},
  volume    = {3},
  pages     = {747--771},
  year      = {2021}
}

@article{pineau2021improving,
  author  = {Joelle Pineau and Philippe Vincent-Lamarre and Koustuv Sinha and Vincent Larivi{\`e}re and Alina Beygelzimer and Florence d'Alch{\'e}-Buc and Emily Fox and Hugo Larochelle},
  title   = {Improving Reproducibility in Machine Learning Research (A Report from the {NeurIPS} 2019 Reproducibility Program)},
  journal = {Journal of Machine Learning Research},
  volume  = {22},
  number  = {164},
  pages   = {1--20},
  year    = {2021},
  url = {https://jmlr.org/papers/v22/20-303.html}
}

@inproceedings{qian2021are,
  author    = {Shangshu Qian and Hung Viet Pham and Thibaud Lutellier and Zeou Hu and Jungwon Kim and Lin Tan and Yaoliang Yu and Jiahao Chen and Sameena Shah},
  title     = {Are My Deep Learning Systems Fair? An Empirical Study of Fixed-Seed Training},
  booktitle = {Advances in Neural Information Processing Systems (NeurIPS)},
  volume    = {34},
  year      = {2021}
}

@inproceedings{summers2021nondeterminism,
  author    = {Cecilia Summers and Michael J. Dinneen},
  title     = {Nondeterminism and Instability in Neural Network Optimization},
  booktitle = {Proceedings of the 38th International Conference on Machine Learning (ICML)},
  pages     = {9913--9922},
  year      = {2021},
  url          = {https://proceedings.mlr.press/v139/summers21a.html}
}

@inproceedings{zhuang2022randomness,
  author    = {Donglin Zhuang and Xingyao Zhang and Shuaiwen Leon Song and Sara Hooker},
  title     = {Randomness in Neural Network Training: Characterizing the Impact of Tooling},
  booktitle = {Proceedings of Machine Learning and Systems (MLSys)},
  volume    = {4},
  year      = {2022}
}

@misc{peng2023fp8lm,
  author       = {Houwen Peng and Kan Wu and Yixuan Wei and Guoshuai Zhao and Yuxiang Yang and Ze Liu and Yifan Xiong and Ziyue Yang and Bolin Ni and Jingcheng Hu and Ruihang Li and Miaosen Zhang and Chen Li and Jia Ning and Ruizhe Wang and Zheng Zhang and Shuguang Liu and Joe Chau and Han Hu and Peng Cheng},
  title        = {{FP8-LM}: Training {FP8} Large Language Models},
  howpublished = {\mbox{arXiv:2310.18313}},
  year         = {2023},
  url          = {https://arxiv.org/abs/2310.18313}
}

@inproceedings{wortsman2024smallscale,
  author    = {Mitchell Wortsman and Peter J. Liu and Lechao Xiao and Katie Everett and Alex Alemi and Ben Adlam and John D. Co-Reyes and Izzeddin Gur and Abhishek Kumar and Roman Novak and Jeffrey Pennington and Jascha Sohl-Dickstein and Kelvin Xu and Jaehoon Lee and Justin Gilmer and Simon Kornblith},
  title     = {Small-Scale Proxies for Large-Scale {Transformer} Training Instabilities},
  booktitle = {Proceedings of the 12th International Conference on Learning Representations (ICLR)},
  year      = {2024}
}

@misc{he2025defeating,
  author       = {Horace He and {Thinking Machines Lab}},
  title        = {Defeating Nondeterminism in {LLM} Inference},
  howpublished = {Thinking Machines Lab: Connectionism},
  year         = {2025},
  doi          = {10.64434/tml.20250910},
  url          = {https://thinkingmachines.ai/blog/defeating-nondeterminism-in-llm-inference/},
  month        = {sep}
}

@inproceedings{atil2025nondeterminism,
  author    = {Berk At{\i}l and Sarp Aykent and Alexa Chittams and Lisheng Fu and Rebecca J. Passonneau and Evan Radcliffe and Guru Rajan Rajagopal and Adam Sloan and Tomasz Tudrej and Ferhan Ture and Zhe Wu and Lixinyu Xu and Breck Baldwin},
  title     = {Non-Determinism of ``Deterministic'' {LLM} System Settings in Hosted Environments},
  booktitle = {Proceedings of the 5th Workshop on Evaluation and Comparison of NLP Systems (Eval4NLP)},
  pages     = {135--148},
  year      = {2025},
  doi          = {10.18653/v1/2025.eval4nlp-1.12},
  url          = {https://aclanthology.org/2025.eval4nlp-1.12/},
  month        = {dec}
}

@inproceedings{zheng2025save,
  author    = {Wenxin Zheng and Bin Xu and Jinyu Gu and Haibo Chen},
  title     = {{SAVE}: Software-Implemented Fault Tolerance for Model Inference against {GPU} Memory Bit Flips},
  booktitle = {Proceedings of the 2025 USENIX Annual Technical Conference (USENIX ATC)},
  year      = {2025},
  pages        = {1585--1604},
  url          = {https://www.usenix.org/conference/atc25/presentation/zheng},
  month        = {jul}
}

@inproceedings{zheng2026sdcs,
  author    = {Wenxin Zheng and Wenxiao Wang and Yun Zhang and Mingcong Han and Bin Xu and Jinyu Gu and Xingda Wei and Haibo Chen and Zuquan Song and Gaohong Liu and Yucheng Nie and Zhe Nan and Zhuolin Zheng and Huan Yu and Shuguang Wang and Ziming Zhou and Hang Zhu and Wencong Xiao and Xin Liu},
  title     = {{SDCs} in the Wild: Characterizing and Diagnosing {SDC-Defective} {GPUs} in Production {LLM} Training (Operational Systems)},
  booktitle = {Proceedings of the 20th USENIX Symposium on Operating Systems Design and Implementation (OSDI)},
  year      = {2026},
  pages        = {1349--1367},
  url          = {https://www.usenix.org/conference/osdi26/presentation/zheng},
  month        = {jul}
}

@article{monniaux2008pitfalls,
  author  = {David Monniaux},
  title   = {The Pitfalls of Verifying Floating-Point Computations},
  journal = {ACM Transactions on Programming Languages and Systems (TOPLAS)},
  volume  = {30},
  number  = {3},
  pages   = {12:1--12:41},
  year    = {2008}
}

@inproceedings{benz2012dynamic,
  author    = {Florian Benz and Andreas Hildebrandt and Sebastian Hack},
  title     = {A Dynamic Program Analysis to Find Floating-Point Accuracy Problems},
  booktitle = {Proceedings of the 33rd ACM SIGPLAN Conference on Programming Language Design and Implementation (PLDI)},
  pages     = {453--462},
  year      = {2012}
}

@inproceedings{bao2013onthefly,
  author    = {Tao Bao and Xiangyu Zhang},
  title     = {On-the-Fly Detection of Instability Problems in Floating-Point Program Execution},
  booktitle = {Proceedings of the ACM SIGPLAN International Conference on Object Oriented Programming Systems Languages \& Applications (OOPSLA)},
  pages     = {817--832},
  year      = {2013}
}

@inproceedings{rubiogonzalez2013precimonious,
  author    = {Cindy Rubio-Gonz{\'a}lez and Cuong Nguyen and Hong Diep Nguyen and James Demmel and William Kahan and Koushik Sen and David H. Bailey and Costin Iancu and David Hough},
  title     = {Precimonious: Tuning Assistant for Floating-Point Precision},
  booktitle = {Proceedings of the International Conference on High Performance Computing, Networking, Storage and Analysis (SC)},
  pages     = {27:1--27:12},
  year      = {2013}
}

@inproceedings{chiang2014efficient,
  author    = {Wei-Fan Chiang and Ganesh Gopalakrishnan and Zvonimir Rakamari{\'c} and Alexey Solovyev},
  title     = {Efficient Search for Inputs Causing High Floating-Point Errors},
  booktitle = {Proceedings of the 19th ACM SIGPLAN Symposium on Principles and Practice of Parallel Programming (PPoPP)},
  pages     = {43--52},
  year      = {2014}
}

@article{boldo2015verified,
  author  = {Sylvie Boldo and Jacques-Henri Jourdan and Xavier Leroy and Guillaume Melquiond},
  title   = {Verified Compilation of Floating-Point Computations},
  journal = {Journal of Automated Reasoning},
  volume  = {54},
  number  = {2},
  pages   = {135--163},
  year    = {2015}
}

@inproceedings{chiang2017rigorous,
  author    = {Wei-Fan Chiang and Mark Baranowski and Ian Briggs and Alexey Solovyev and Ganesh Gopalakrishnan and Zvonimir Rakamari{\'c}},
  title     = {Rigorous Floating-Point Mixed-Precision Tuning},
  booktitle = {Proceedings of the 44th ACM SIGPLAN Symposium on Principles of Programming Languages (POPL)},
  pages     = {300--315},
  year      = {2017},
  doi          = {10.1145/3009837.3009846}
}

@inproceedings{sanchezstern2018finding,
  author    = {Alex Sanchez-Stern and Pavel Panchekha and Sorin Lerner and Zachary Tatlock},
  title     = {Finding Root Causes of Floating Point Error},
  booktitle = {Proceedings of the 39th ACM SIGPLAN Conference on Programming Language Design and Implementation (PLDI)},
  pages     = {256--269},
  year      = {2018}
}

@inproceedings{becker2019icing,
  author    = {Heiko Becker and Eva Darulova and Magnus O. Myreen and Zachary Tatlock},
  title     = {Icing: Supporting Fast-Math Style Optimizations in a Verified Compiler},
  booktitle = {Proceedings of the 31st International Conference on Computer Aided Verification (CAV)},
  pages     = {155--173},
  year      = {2019},
  doi          = {10.1007/978-3-030-25543-5_10}
}

@inproceedings{laguna2019fpchecker,
  author    = {Ignacio Laguna},
  title     = {{FPChecker}: Detecting Floating-Point Exceptions in {GPU} Applications},
  booktitle = {Proceedings of the 34th IEEE/ACM International Conference on Automated Software Engineering (ASE)},
  pages     = {1126--1129},
  year      = {2019},
  doi          = {10.1109/ASE.2019.00118}
}

@inproceedings{laguna2020varity,
  author    = {Ignacio Laguna},
  title     = {{VARITY}: Quantifying Floating-Point Variations in {HPC} Systems Through Randomized Testing},
  booktitle = {Proceedings of the 34th IEEE International Parallel and Distributed Processing Symposium (IPDPS)},
  pages     = {622--633},
  year      = {2020},
  doi          = {10.1109/IPDPS47924.2020.00070}
}

@inproceedings{guo2020pliner,
  author    = {Hui Guo and Ignacio Laguna and Cindy Rubio-Gonz{\'a}lez},
  title     = {{pLiner}: Isolating Lines of Floating-Point Code for Compiler-Induced Variability},
  booktitle = {Proceedings of the International Conference for High Performance Computing, Networking, Storage and Analysis (SC)},
  year      = {2020},
  doi          = {10.1109/SC41405.2020.00053},
  pages        = {1--14}
}

@inproceedings{demoura2008z3,
  author    = {Leonardo de Moura and Nikolaj Bj{\o}rner},
  title     = {{Z3}: An Efficient {SMT} Solver},
  booktitle = {Proceedings of the 14th International Conference on Tools and Algorithms for the Construction and Analysis of Systems (TACAS)},
  year      = {2008},
  doi          = {10.1007/978-3-540-78800-3_24},
  pages        = {337--340}
}

@inproceedings{barbosa2022cvc5,
  author    = {Haniel Barbosa and Clark Barrett and Martin Brain and Gereon Kremer and Hanna Lachnitt and Makai Mann and Abdalrhman Mohamed and Mudathir Mohamed and Aina Niemetz and Andres N{\"o}tzli and Alex Ozdemir and Mathias Preiner and Andrew Reynolds and Ying Sheng and Cesare Tinelli and Yoni Zohar},
  title     = {{cvc5}: A Versatile and Industrial-Strength {SMT} Solver},
  booktitle = {Proceedings of the 28th International Conference on Tools and Algorithms for the Construction and Analysis of Systems (TACAS)},
  year      = {2022},
  doi          = {10.1007/978-3-030-99524-9_24},
  pages        = {415--442}
}

@inproceedings{niemetz2023bitwuzla,
  author    = {Aina Niemetz and Mathias Preiner},
  title     = {Bitwuzla},
  booktitle = {Proceedings of the 35th International Conference on Computer Aided Verification (CAV)},
  year      = {2023},
  doi          = {10.1007/978-3-031-37703-7_1},
  pages        = {3--17}
}

@inproceedings{cimatti2013mathsat5,
  author    = {Alessandro Cimatti and Alberto Griggio and Bastiaan Joost Schaafsma and Roberto Sebastiani},
  title     = {The {MathSAT5} {SMT} Solver},
  booktitle = {Proceedings of the 19th International Conference on Tools and Algorithms for the Construction and Analysis of Systems (TACAS)},
  year      = {2013},
  doi          = {10.1007/978-3-642-36742-7_7},
  pages        = {93--107}
}

@inproceedings{rummer2010fp,
  author    = {Philipp R{\"u}mmer and Thomas Wahl},
  title     = {An {SMT-LIB} Theory of Binary Floating-Point Arithmetic},
  booktitle = {Proceedings of the 8th International Workshop on Satisfiability Modulo Theories (SMT)},
  year      = {2010}
}

@inproceedings{brain2015automating,
  author    = {Martin Brain and Cesare Tinelli and Philipp R{\"u}mmer and Thomas Wahl},
  title     = {An Automatable Formal Semantics for {IEEE-754} Floating-Point Arithmetic},
  booktitle = {Proceedings of the 22nd IEEE Symposium on Computer Arithmetic (ARITH)},
  year      = {2015},
  doi          = {10.1109/arith.2015.26},
  pages        = {160--167}
}

@inproceedings{brain2019symfpu,
  author    = {Martin Brain and Florian Schanda and Youcheng Sun},
  title     = {Building Better Bit-Blasting for Floating-Point Problems},
  booktitle = {Proceedings of the 25th International Conference on Tools and Algorithms for the Construction and Analysis of Systems (TACAS)},
  year      = {2019},
  doi          = {10.1007/978-3-030-17462-0_5},
  pages        = {79--98}
}

@inproceedings{panchekha2015herbie,
  author    = {Pavel Panchekha and Alex Sanchez-Stern and James R. Wilcox and Zachary Tatlock},
  title     = {Automatically Improving Accuracy for Floating Point Expressions},
  booktitle = {Proceedings of the 36th ACM SIGPLAN Conference on Programming Language Design and Implementation (PLDI)},
  pages     = {1--11},
  year      = {2015},
  doi          = {10.1145/2737924.2737959}
}

@inproceedings{solovyev2015fptaylor,
  author    = {Alexey Solovyev and Charles Jacobsen and Zvonimir Rakamari{\'c} and Ganesh Gopalakrishnan},
  title     = {Rigorous Estimation of Floating-Point Round-off Errors with Symbolic {Taylor} Expansions},
  booktitle = {Proceedings of the 20th International Symposium on Formal Methods (FM)},
  year      = {2015},
  doi          = {10.1007/978-3-319-19249-9_33},
  pages        = {532--550}
}

@inproceedings{darulova2014rosa,
  author    = {Eva Darulova and Viktor Kuncak},
  title     = {Sound Compilation of Reals},
  booktitle = {Proceedings of the 41st ACM SIGPLAN-SIGACT Symposium on Principles of Programming Languages (POPL)},
  year      = {2014},
  pages        = {235--248}
}

@inproceedings{darulova2018daisy,
  author    = {Eva Darulova and Anastasiia Izycheva and Fariha Nasir and Fabian Ritter and Heiko Becker and Robert Bastian},
  title     = {Daisy - Framework for Analysis and Optimization of Numerical Programs (Tool Paper)},
  booktitle = {Proceedings of the 24th International Conference on Tools and Algorithms for the Construction and Analysis of Systems (TACAS)},
  year      = {2018},
  doi = {10.1007/978-3-319-89960-2_15},
  pages = {270--287}
}

@inproceedings{delmas2009fluctuat,
  author    = {David Delmas and Eric Goubault and Sylvie Putot and Jean Souyris and Karim Tekkal and Franck V{\'e}drine},
  title     = {Towards an Industrial Use of {FLUCTUAT} on Safety-Critical Avionics Software},
  booktitle = {Proceedings of the 14th International Workshop on Formal Methods for Industrial Critical Systems (FMICS)},
  year      = {2009},
  pages        = {53--69}
}

@article{dedinechin2011gappa,
  author  = {Florent de Dinechin and Christoph Lauter and Guillaume Melquiond},
  title   = {Certifying the Floating-Point Implementation of an Elementary Function Using {Gappa}},
  journal = {IEEE Transactions on Computers},
  volume  = {60},
  number  = {2},
  pages   = {242--253},
  year    = {2011},
  doi          = {10.1109/TC.2010.128}
}

@inproceedings{damouche2017fpbench,
  author    = {Nasrine Damouche and Matthieu Martel and Pavel Panchekha and Chen Qiu and Alexander Sanchez-Stern and Zachary Tatlock},
  title     = {Toward a Standard Benchmark Format and Suite for Floating-Point Analysis},
  booktitle = {Numerical Software Verification, 9th International Workshop, NSV 2016, Revised Selected Papers},
  year      = {2017}
}

@inproceedings{titolo2018precisa,
  author    = {Laura Titolo and Marco A. Feli{\'u} and Mariano Moscato and C{\'e}sar A. Mu{\~n}oz},
  title     = {An Abstract Interpretation Framework for the Round-Off Error Analysis of Floating-Point Programs},
  booktitle = {Proceedings of the 19th International Conference on Verification, Model Checking, and Abstract Interpretation (VMCAI)},
  year      = {2018},
  doi          = {10.1007/978-3-319-73721-8_24},
  pages        = {516--537}
}

@inproceedings{vakkalanka2008isp,
  author    = {Sarvani S. Vakkalanka and Subodh Sharma and Ganesh Gopalakrishnan and Robert M. Kirby},
  title     = {{ISP}: A Tool for Model Checking {MPI} Programs},
  booktitle = {Proceedings of the 13th ACM SIGPLAN Symposium on Principles and Practice of Parallel Programming (PPoPP)},
  year      = {2008},
  doi          = {10.1145/1345206.1345258},
  pages        = {285--286}
}

@inproceedings{vo2010dampi,
  author    = {Anh Vo and Sriram Aananthakrishnan and Ganesh Gopalakrishnan and Bronis R. de Supinski and Martin Schulz and Greg Bronevetsky},
  title     = {A Scalable and Distributed Dynamic Formal Verifier for {MPI} Programs},
  booktitle = {Proceedings of the ACM/IEEE International Conference for High Performance Computing, Networking, Storage and Analysis (SC)},
  year      = {2010},
  pages        = {1--10}
}

@inproceedings{hilbrich2012must,
  author    = {Tobias Hilbrich and Joachim Protze and Martin Schulz and Bronis R. de Supinski and Matthias S. M{\"u}ller},
  title     = {{MPI} Runtime Error Detection with {MUST}: Advances in Deadlock Detection},
  booktitle = {Proceedings of the International Conference on High Performance Computing, Networking, Storage and Analysis (SC)},
  year      = {2012},
  doi          = {10.1109/SC.2012.79}
}

@inproceedings{siegel2015civl,
  author    = {Stephen F. Siegel and Manchun Zheng and Ziqing Luo and Timothy K. Zirkel and Andre V. Marianiello and John G. Edenhofner and Matthew B. Dwyer and Michael S. Rogers},
  title     = {{CIVL}: The Concurrency Intermediate Verification Language},
  booktitle = {Proceedings of the International Conference for High Performance Computing, Networking, Storage and Analysis (SC)},
  year      = {2015},
  doi          = {10.1145/2807591.2807635},
  pages        = {61:1--61:12}
}

@article{siegel2011tass,
  author  = {Stephen F. Siegel and Timothy K. Zirkel},
  title   = {{TASS}: The Toolkit for Accurate Scientific Software},
  journal = {Mathematics in Computer Science},
  volume  = {5},
  number  = {4},
  pages   = {395--426},
  year    = {2011}
}

@inproceedings{forejt2014mopper,
  author    = {Vojt{\v{e}}ch Forejt and Daniel Kroening and Ganesh Narayanaswamy and Subodh Sharma},
  title     = {Precise Predictive Analysis for Discovering Communication Deadlocks in {MPI} Programs},
  booktitle = {Proceedings of the 19th International Symposium on Formal Methods (FM)},
  year      = {2014},
  doi          = {10.1007/978-3-319-06410-9_19}
}

@inproceedings{yu2020mpisv,
  author    = {Hengbiao Yu and Zhenbang Chen and Xianjin Fu and Ji Wang and Zhendong Su and Jun Sun and Chun Huang and Wei Dong},
  title     = {Symbolic Verification of Message Passing Interface Programs},
  booktitle = {Proceedings of the 42nd ACM/IEEE International Conference on Software Engineering (ICSE)},
  year      = {2020},
  doi          = {10.1145/3377811.3380419},
  pages        = {1248--1260}
}

@article{siegel2008combining,
  author  = {Stephen F. Siegel and Anastasia Mironova and George S. Avrunin and Lori A. Clarke},
  title   = {Combining Symbolic Execution with Model Checking to Verify Parallel Numerical Programs},
  journal = {ACM Transactions on Software Engineering and Methodology (TOSEM)},
  volume  = {17},
  number  = {2},
  pages   = {10:1--10:34},
  year    = {2008},
  doi          = {10.1145/1348250.1348256}
}

@inproceedings{hawblitzel2015ironfleet,
  author    = {Chris Hawblitzel and Jon Howell and Manos Kapritsos and Jacob R. Lorch and Bryan Parno and Michael L. Roberts and Srinath Setty and Brian Zill},
  title     = {{IronFleet}: Proving Practical Distributed Systems Correct},
  booktitle = {Proceedings of the 25th Symposium on Operating Systems Principles (SOSP)},
  year      = {2015}
}

@inproceedings{wilcox2015verdi,
  author    = {James R. Wilcox and Doug Woos and Pavel Panchekha and Zachary Tatlock and Xi Wang and Michael D. Ernst and Thomas Anderson},
  title     = {{Verdi}: A Framework for Implementing and Formally Verifying Distributed Systems},
  booktitle = {Proceedings of the 36th ACM SIGPLAN Conference on Programming Language Design and Implementation (PLDI)},
  year      = {2015},
  doi          = {10.1145/2737924.2737958}
}

@inproceedings{padon2016ivy,
  author    = {Oded Padon and Kenneth L. McMillan and Aurojit Panda and Mooly Sagiv and Sharon Shoham},
  title     = {{Ivy}: Safety Verification by Interactive Generalization},
  booktitle = {Proceedings of the 37th ACM SIGPLAN Conference on Programming Language Design and Implementation (PLDI)},
  year      = {2016}
}

@inproceedings{lorch2020armada,
  author    = {Jacob R. Lorch and Yixuan Chen and Manos Kapritsos and Bryan Parno and Shaz Qadeer and Upamanyu Sharma and James R. Wilcox and Xueyuan Zhao},
  title     = {{Armada}: Low-Effort Verification of High-Performance Concurrent Programs},
  booktitle = {Proceedings of the 41st ACM SIGPLAN Conference on Programming Language Design and Implementation (PLDI)},
  year      = {2020},
  doi          = {10.1145/3385412.3385971},
  pages        = {197--210}
}

@inproceedings{nelson2017hyperkernel,
  author    = {Luke Nelson and Helgi Sigurbjarnarson and Kaiyuan Zhang and Dylan Johnson and James Bornholt and Emina Torlak and Xi Wang},
  title     = {{Hyperkernel}: Push-Button Verification of an {OS} Kernel},
  booktitle = {Proceedings of the 26th Symposium on Operating Systems Principles (SOSP)},
  year      = {2017}
}

@inproceedings{nelson2019serval,
  author    = {Luke Nelson and James Bornholt and Ronghui Gu and Andrew Baumann and Emina Torlak and Xi Wang},
  title     = {Scaling Symbolic Evaluation for Automated Verification of Systems Code with {Serval}},
  booktitle = {Proceedings of the 27th ACM Symposium on Operating Systems Principles (SOSP)},
  year      = {2019},
  doi          = {10.1145/3341301.3359641}
}

@article{leroy2009compcert,
  author  = {Xavier Leroy},
  title   = {Formal Verification of a Realistic Compiler},
  journal = {Communications of the ACM},
  volume  = {52},
  number  = {7},
  pages   = {107--115},
  year    = {2009},
  doi          = {10.1145/1538788.1538814}
}

@inproceedings{zhao2012vellvm,
  author    = {Jianzhou Zhao and Santosh Nagarakatte and Milo M. K. Martin and Steve Zdancewic},
  title     = {Formalizing the {LLVM} Intermediate Representation for Verified Program Transformations},
  booktitle = {Proceedings of the 39th Annual ACM SIGPLAN-SIGACT Symposium on Principles of Programming Languages (POPL)},
  year      = {2012},
  pages        = {427--440}
}

@inproceedings{pnueli1998translation,
  author    = {Amir Pnueli and Michael Siegel and Eli Singerman},
  title     = {Translation Validation},
  booktitle = {Proceedings of the 4th International Conference on Tools and Algorithms for the Construction and Analysis of Systems (TACAS)},
  year      = {1998},
  doi          = {10.1007/BFB0054170},
  pages        = {151--166}
}

@inproceedings{necula2000translation,
  author    = {George C. Necula},
  title     = {Translation Validation for an Optimizing Compiler},
  booktitle = {Proceedings of the ACM SIGPLAN Conference on Programming Language Design and Implementation (PLDI)},
  year      = {2000},
  doi          = {10.1145/349299.349314},
  pages        = {83--94}
}

@inproceedings{lopes2015alive,
  author    = {Nuno P. Lopes and David Menendez and Santosh Nagarakatte and John Regehr},
  title     = {Provably Correct Peephole Optimizations with {Alive}},
  booktitle = {Proceedings of the 36th ACM SIGPLAN Conference on Programming Language Design and Implementation (PLDI)},
  year      = {2015},
  pages        = {22--32}
}

@inproceedings{lopes2021alive2,
  author    = {Nuno P. Lopes and Juneyoung Lee and Chung-Kil Hur and Zhengyang Liu and John Regehr},
  title     = {{Alive2}: Bounded Translation Validation for {LLVM}},
  booktitle = {Proceedings of the 42nd ACM SIGPLAN International Conference on Programming Language Design and Implementation (PLDI)},
  year      = {2021},
  doi          = {10.1145/3453483.3454030}
}

@misc{sasnauskas2017souper,
  author       = {Raimondas Sasnauskas and Yang Chen and Peter Collingbourne and Jeroen Ketema and Gratian Lup and Jubi Taneja and John Regehr},
  title        = {{Souper}: A Synthesizing Superoptimizer},
  howpublished = {\mbox{arXiv:1711.04422}},
  year         = {2017},
  url          = {https://arxiv.org/abs/1711.04422}
}

@inproceedings{churchill2019semantic,
  author    = {Berkeley Churchill and Oded Padon and Rahul Sharma and Alex Aiken},
  title     = {Semantic Program Alignment for Equivalence Checking},
  booktitle = {Proceedings of the 40th ACM SIGPLAN Conference on Programming Language Design and Implementation (PLDI)},
  year      = {2019},
  doi          = {10.1145/3314221.3314596},
  pages        = {1027--1040}
}

@inproceedings{person2008differential,
  author    = {Suzette Person and Matthew B. Dwyer and Sebastian Elbaum and Corina S. P{\u{a}}s{\u{a}}reanu},
  title     = {Differential Symbolic Execution},
  booktitle = {Proceedings of the 16th ACM SIGSOFT International Symposium on Foundations of Software Engineering (FSE)},
  year      = {2008}
}

@inproceedings{lahiri2012symdiff,
  author    = {Shuvendu K. Lahiri and Chris Hawblitzel and Ming Kawaguchi and Henrique Reb{\^e}lo},
  title     = {{SYMDIFF}: A Language-Agnostic Semantic Diff Tool for Imperative Programs},
  booktitle = {Proceedings of the 24th International Conference on Computer Aided Verification (CAV)},
  year      = {2012}
}

@inproceedings{cadar2008klee,
  author    = {Cristian Cadar and Daniel Dunbar and Dawson Engler},
  title     = {{KLEE}: Unassisted and Automatic Generation of High-Coverage Tests for Complex Systems Programs},
  booktitle = {Proceedings of the 8th USENIX Symposium on Operating Systems Design and Implementation (OSDI)},
  year      = {2008},
  url          = {https://www.usenix.org/conference/osdi-08/klee-unassisted-and-automatic-generation-high-coverage-tests-complex-systems}
}

@inproceedings{guo2008r2,
  author    = {Zhenyu Guo and Xi Wang and Jian Tang and Xuezheng Liu and Zhilei Xu and Ming Wu and M. Frans Kaashoek and Zheng Zhang},
  title     = {{R2}: An Application-Level Kernel for Record and Replay},
  booktitle = {Proceedings of the 8th USENIX Symposium on Operating Systems Design and Implementation (OSDI)},
  year      = {2008},
  url          = {https://www.usenix.org/legacy/events/osdi08/tech/full_papers/guo/guo_html/index.html}
}

@inproceedings{laadan2010scribe,
  author    = {Oren Laadan and Nicolas Viennot and Jason Nieh},
  title     = {Transparent, Lightweight Application Execution Replay on Commodity Multiprocessor Operating Systems},
  booktitle = {Proceedings of the ACM SIGMETRICS International Conference on Measurement and Modeling of Computer Systems (SIGMETRICS)},
  year      = {2010},
  doi          = {10.1145/1811039.1811057},
  pages        = {155--166}
}

@inproceedings{ocallahan2017rr,
  author    = {Robert O'Callahan and Chris Jones and Nathan Froyd and Kyle Huey and Albert Noll and Nimrod Partush},
  title     = {Engineering Record and Replay for Deployability},
  booktitle = {Proceedings of the USENIX Annual Technical Conference (USENIX ATC)},
  year      = {2017},
  pages        = {377--389},
  url          = {https://www.usenix.org/conference/atc17/technical-sessions/presentation/ocallahan}
}

@inproceedings{patil2010pinplay,
  author    = {Harish Patil and Cristiano Pereira and Mack Stallcup and Gregory Lueck and James Cownie},
  title     = {{PinPlay}: A Framework for Deterministic Replay and Reproducible Analysis of Parallel Programs},
  booktitle = {Proceedings of the 8th Annual IEEE/ACM International Symposium on Code Generation and Optimization (CGO)},
  year      = {2010}
}

\end{document}